\pdfoutput=1

\documentclass[aps,prb,twocolumn,superscriptaddress,longbibliography]{revtex4-2}

\usepackage{amsmath,amssymb}
\usepackage{graphicx}
\usepackage{xcolor}
\usepackage{hyperref}
\usepackage{bm}
\usepackage{booktabs}

\hypersetup{colorlinks=true,linkcolor=blue,citecolor=blue,urlcolor=blue}

\input{r2_numbers.tex}
\expandafter\def\csname rn@encut/n_orig\endcsname{48}
\expandafter\def\csname ri@encut/n_orig\endcsname{48}
\expandafter\def\csname rn@encut/n_new\endcsname{22}
\expandafter\def\csname ri@encut/n_new\endcsname{22}
\expandafter\def\csname rn@encut/n_low\endcsname{16}
\expandafter\def\csname ri@encut/n_low\endcsname{16}
\expandafter\def\csname rn@encut/ratio_min\endcsname{0.39}
\expandafter\def\csname ri@encut/ratio_min\endcsname{0.39}
\expandafter\def\csname rn@encut/ratio_max\endcsname{0.89}
\expandafter\def\csname ri@encut/ratio_max\endcsname{0.89}
\expandafter\def\csname rn@encut/n_converged\endcsname{16}
\expandafter\def\csname ri@encut/n_converged\endcsname{16}
\expandafter\def\csname rn@encut/n_over_20meV\endcsname{11}
\expandafter\def\csname ri@encut/n_over_20meV\endcsname{11}
\expandafter\def\csname rn@encut/median_shift_meV\endcsname{46}
\expandafter\def\csname ri@encut/median_shift_meV\endcsname{46}
\expandafter\def\csname rn@encut/max_shift_eV\endcsname{1.07}
\expandafter\def\csname ri@encut/max_shift_eV\endcsname{1.07}
\expandafter\def\csname rn@encut/second_shift_eV\endcsname{0.19}
\expandafter\def\csname ri@encut/second_shift_eV\endcsname{0.19}
\expandafter\def\csname rn@encut/max_150_meV\endcsname{9}
\expandafter\def\csname ri@encut/max_150_meV\endcsname{9}
\expandafter\def\csname rn@encut/max_shift_el\endcsname{Na}
\expandafter\def\csname rn@encut/low_list\endcsname{Ba, Ca, Cs, Cu, Hf, K, Mn, Mo, Na, Rb, Re, Ru, Sc, Sr, Ta and V}

\newcommand{\GoodallSolvents}{Ce, Co, Fe, Hf, Mn, Sm, Sr, Ti, Zr}
\newcommand{\GoodallIsoMiss}{Au--Pt, Cu--Rh, La--Y, Nd--Sc, Nd--Y}

\newcommand{\OrdUnnamed}{Mo--Nb, Mo--Ta and Ta--W}
\newcommand{\OrdUnnamedModels}{B2\_BCC}
\newcommand{\OrdOtherNotVone}{Pr--Y}

\newcommand{\Fm}[1]{\rn{prim_sets/sets/#1/macro}}
\newcommand{\Fci}[1]{$[\rn{prim_sets/sets/#1/ci95/0},\rn{prim_sets/sets/#1/ci95/1}]$}
\newcommand{\Fpc}[2]{\rn{prim_sets/sets/#1/per_class/#2}}
\newcommand{\Pd}[1]{$\rs{prim_sets/paired/#1/delta}$}
\newcommand{\Pc}[1]{$[\rs{prim_sets/paired/#1/ci95/0},\rs{prim_sets/paired/#1/ci95/1}]$}
\newcommand{\Py}[1]{$[\rs{prim_sets/paired/#1/dyadic_ci95/0},\rs{prim_sets/paired/#1/dyadic_ci95/1}]$}
\newcommand{\Gd}[1]{$\rs{#1/delta}$}
\newcommand{\Gc}[1]{$[\rs{#1/ci95/0},\rs{#1/ci95/1}]$}
\newcommand{\Gy}[1]{$[\rs{#1/dyadic_ci95/0},\rs{#1/dyadic_ci95/1}]$}
\newcommand{\Ab}[1]{prim_abl/ablation/#1}
\newcommand{\Ct}[1]{prim_ctl/controls/#1}
\newcommand{\LS}{label_stats/v2.1/970}
\newcommand{\KA}[1]{\rn{label_stats/agreement/thr2_T298/v1.0/#1/kappa}}

\begin{document}

\title{Composition statistics, convex-hull stability and orbital descriptors for
       binary-alloy phase behaviour: a $970$-system CALPHAD-labelled benchmark}

\author{Md Faiz Akhtar}
\affiliation{Department of Materials Science and Engineering,
             Indian Institute of Technology Kanpur, Kanpur 208016, UP, India}

\author{Nilesh P. Gurao}
\affiliation{Department of Materials Science and Engineering,
             Indian Institute of Technology Kanpur, Kanpur 208016, UP, India}

\author{Somnath Bhowmick}
\email{bsomnath@iitk.ac.in}
\affiliation{Department of Materials Science and Engineering,
             Indian Institute of Technology Kanpur, Kanpur 208016, UP, India}

\date{\today}

\begin{abstract}
We label $970$ binary systems over $69$ elements with one or more of four phase-behaviour
classes (isomorphous, partial, immiscible, intermetallic), extracted algorithmically from
\textsc{pycalphad} equilibrium calculations of published CALPHAD assessments, and
cross-link them to a three-source DFT database of $127{,}487$ entries for $2{,}628$ binaries.  Under
leave-one-element-out validation a $132$-feature composition representation (MAGPIE)
reaches macro-$F_1$ \Fm{MAGPIE}, and per-system convex-hull stability adds
\Pd{MAGPIE+hull - MAGPIE} (dyadic $95\%$ CI \Py{MAGPIE+hull - MAGPIE}), a gain that
survives missingness controls, is smaller measured against composition plus a count of
experimentally reported structures (\Gd{prim_icsd/controls/hull gain given n_icsd}, \Gy{prim_icsd/controls/hull gain given n_icsd}, $\ri{prim_icsd/controls/hull gain given n_icsd/n}$ systems), and is reproduced, though not always
resolved, with hull features from any single database.  A nine-descriptor set
(COMPASS-9) built from vacuum-aligned free-atom PBE eigenvalues, Harrison tight-binding
couplings with tabulated radii, size, electronegativity and periodic-group distance
reaches \Fm{COMPASS-9}, not resolved from a three-feature Miedema model
(\Pd{COMPASS-9 - Miedema}, dyadic \Py{COMPASS-9 - Miedema}), and \rn{prim_sets/paired/MAGPIE - COMPASS-9/delta} below MAGPIE.
Its orbital-energy and coupling block is jointly load-bearing on its own
(\Gd{\Ab{COMPASS-9 -[orbital D1-D3,D5,D6]}}) but has no resolved contribution once the hull is present
(\Gd{\Ab{COMPASS-9+hull -[orbital D1-D3,D5,D6]}}),
and COMPASS adds nothing to MAGPIE plus hull (\Pd{COMPASS+MAGPIE+hull - MAGPIE+hull}).
In both representations the largest attribution falls on the periodic-group axis of the
Pettifor picture (in COMPASS-9 size leads only for the partial class); within COMPASS-9 the electronegativity difference adds nothing
once the group distance is present.  The labels,
inputs, descriptors, folds and code are available from the authors, with predictions and conformal sets for the
$\ri{q22_summary/n_unassessed}$ unassessed binaries of the $68$ elements with DFT data.
\end{abstract}

\maketitle

\section{Introduction}\label{sec:intro}

Whether two metals form a continuous solid solution, dissolve each other only partially,
separate, or form intermediate compounds is the first question of alloy design, and the
classical answers are few-parameter rules: the size and electronegativity criteria of
Hume--Rothery~\cite{humerothery1926,humerothery1934}, the Darken--Gurry map~\cite{darken1953}, Miedema's
cellular model~\cite{miedema1973,miedema1980,deboer1988}, and the structure maps of
Pettifor~\cite{pettifor1984}, Zunger~\cite{zunger1980} and Villars~\cite{villars1983}.  Large computed data sets now exist, from
high-throughput first-principles surveys of binary alloys~\cite{curtarolo2005,hart2013} and the
open DFT databases~\cite{jain2013mp,saal2013oqmd,kirklin2015oqmd,choudhary2020jarvis} to machine-learned
classifications of binary phase diagrams~\cite{deffrennes2022}, and composition
representations such as MAGPIE~\cite{ward2016general} have become the default input for
learning materials properties from elemental data.  What is missing is a benchmark on which
these routes can be compared under one protocol, with labels taken from assessed phase
diagrams by a stated, reproducible rule, and with the bounded-solubility regime kept as a
class of its own rather than folded into immiscibility.

This paper builds such a benchmark and uses it to ask three questions.  (i)~How far do
composition statistics and classical rules go, and does first-principles information add
to them?  (ii)~If it does, which DFT quantity carries the gain: per-element bonding or the
per-system convex hull?  (iii)~Do descriptors built from free-atom orbital energies~\cite{ghiringhelli2015} and
Harrison tight-binding couplings~\cite{harrison1989}, in the tradition of the $d$-band
theory of transition-metal cohesion~\cite{friedel1969,watson1978,pettifor1979}, carry
information that tabulated elemental properties and the hull do not?

The answers are, in brief: composition statistics are the strongest single representation;
the per-system hull adds to them, by an amount that shrinks, and is not resolved under every
control, when a count of experimentally reported structures is included; and the orbital
descriptors (COMPASS, a chemical-orbital mismatch, periodicity and size set) are not resolved from the Miedema model and are below composition statistics.
Their orbital-energy and coupling block has no resolved contribution once the hull is present, and COMPASS
adds nothing to composition statistics plus hull, although COMPASS-9 with the hull remains
well above the hull alone.  We regard the negative part, established with fixed inputs and
paired intervals, as useful: in this benchmark the largest attribution falls on the periodic-group axis that the
Pettifor picture already names, with size, the Hume--Rothery axis, leading for the partial class, and the tight-binding couplings add no
resolved information beyond them and the hull.

The contributions are: (a)~a $970$-system, four-class multi-label benchmark over $69$
elements, labelled algorithmically from equilibrium calculations of CALPHAD assessments,
with its agreement with a preliminary manual reading, its threshold and temperature
sensitivity, and its cross-link to a three-source DFT database (Sec.~\ref{sec:resource});
(b)~a single-protocol comparison of composition statistics, classical rules, per-system
DFT stability and physics-built descriptors, with seed variance, two bootstrap schemes and
three designated primary comparisons (Secs.~\ref{sec:methods}--\ref{sec:results}); and
(c)~predictions, with conformal prediction sets, for the binaries of the same elements
that have no assessment (Sec.~\ref{sec:unassessed}).

\section{Benchmark}\label{sec:resource}

\paragraph*{Elements and assessments.}
The benchmark spans $69$ elements: the alkali (Li--Cs) and alkaline-earth (Be--Ba)
metals, the $3d$, $4d$ (without Tc) and $5d$ transition metals including Zn, Cd and Hg,
the $p$-block metals (Al, Ga, In, Tl, Sn, Pb, Bi) and metalloids (Si, Ge, As, Sb, Te),
the lanthanides La--Lu (without Pm), and Th, U, Np, Pu and Am.  For every pair with an
assessed thermodynamic description in the open SGTE collection of binary
datasets~\cite{hallstedt2025} we take the most recent assessment ($970$ systems;
publication years $1979$--$2025$, median $2012$).  Am has no DFT record and no Miedema
parameters, so every learning result uses the $\ri{prim_sets/N}$ systems of the other
$68$ elements.

\paragraph*{Equilibrium grids.}
For each system \textsc{pycalphad}~\cite{pycalphad} (version 0.11.1) evaluates the
equilibrium on $150$ compositions ($x=0.001$--$0.999$) and $280$ temperatures
($298.15$--$5273.15$~K, step $17.8$~K).  We keep every equilibrium vertex (phase name,
composition and site fractions), not only the set of stable phase names: two coexisting
vertices of the same phase, as in a solid-state miscibility gap, remain two vertices.
Ordered states of order--disorder models (for example the L1$_2$/A1 and B2/A2 partitions
of a single Gibbs-energy description) are identified from their site fractions (sublattice
occupations differing by more than $0.02$) and named as ordered phases; disordered
states are named by their parent structure.  Temperatures above the first isotherm on
which every composition is fluid are discarded.  Two conventions that Thermo-Calc reads and
\textsc{pycalphad} 0.11 silently ignores are corrected when a database is loaded:
end-member parameters written with the interaction keyword L instead of G (in
$\ri{r3_summary/n_regrid_L}$ databases, Cu--Pd and Al--Co), which \textsc{pycalphad} assigns to
neither, and abbreviated phase names in parameter lines ($\ri{r3_summary/n_regrid_abbrev}$
databases), whose parameters it drops.  The
$\ri{r3_summary/n_low_band}$ systems without a fully solid isotherm at or above $298$~K (alkali
metals, Hg, Ga) receive $\ri{r3_summary/low_band_n_T}$ further isotherms at the same spacing down
to $\ri{r3_summary/low_band_Tmin}$~K.  Below the stated lower limit of a Gibbs-energy function its lowest
temperature range is extrapolated (\textsc{pycalphad} does this itself; we make it explicit down to
$\ri{r3_summary/low_band_extend_to}$~K, which changes no grid and leaves every Gibbs energy at and above $298.15$~K
unchanged, checked on all $\ri{r3_summary/gate_tmin_n}$ databases).  In $\ri{r4_summary/low_band/n_read_below_stated_range}$
of these systems the label rests on at least one temperature-dependent function used below its stated range; they
are flagged in the label files.  Every one of the $970$ grids was computed to completion (Sec.~S1).

\paragraph*{Algorithmic labels.}
The four classes are read from the vertex grid by fixed rules (code and per-system
intermediate quantities are provided; Sec.~S1 of the Supplemental Material).  The terminal
solutions are the phases of the most $A$-rich and most $B$-rich compositions.
\emph{Isomorphous}: on at least one isotherm every composition is a single vertex of a
disordered terminal-solution phase.  \emph{Partial}: not isomorphous, and the terminal
solid solubility, taken from the tie-line vertex compositions, exceeds $2$~at.\% on at least
one side at some temperature.  \emph{Immiscible}: at the reading temperature ($298.15$~K,
or, for a system with a fluid there, the highest fully solid isotherm below it)
there is a direct two-phase field between the two terminal phases, with a composition gap
above $5$~at.\% and solubility at most $2$~at.\% on both sides.  \emph{Intermetallic}: at least
one non-fluid phase that is not a terminal solution, or is an ordered superstructure, is
present on at least three isotherms (single-isotherm occurrences are degenerate vertices at
invariant temperatures).  An ordered state of an order--disorder model counts only if the
phase table of the compilation~\cite{hallstedt2025} names a compound of that phase in the
system; otherwise it is read as its disordered parent.  The classes are not exclusive.  Only the immiscible class uses a
reading temperature; the partial, isomorphous and intermetallic definitions are
temperature-independent.  Every system receives an algorithmic label; no manual label is
used.  These are labels of the CALPHAD models, not of experiment: $298$~K solubilities
in particular are extrapolations of assessments fitted to higher-temperature data, which is
why we also report a reading at half the lower melting temperature.

\begin{figure}[tbp]
  \centering
  \includegraphics[width=\columnwidth]{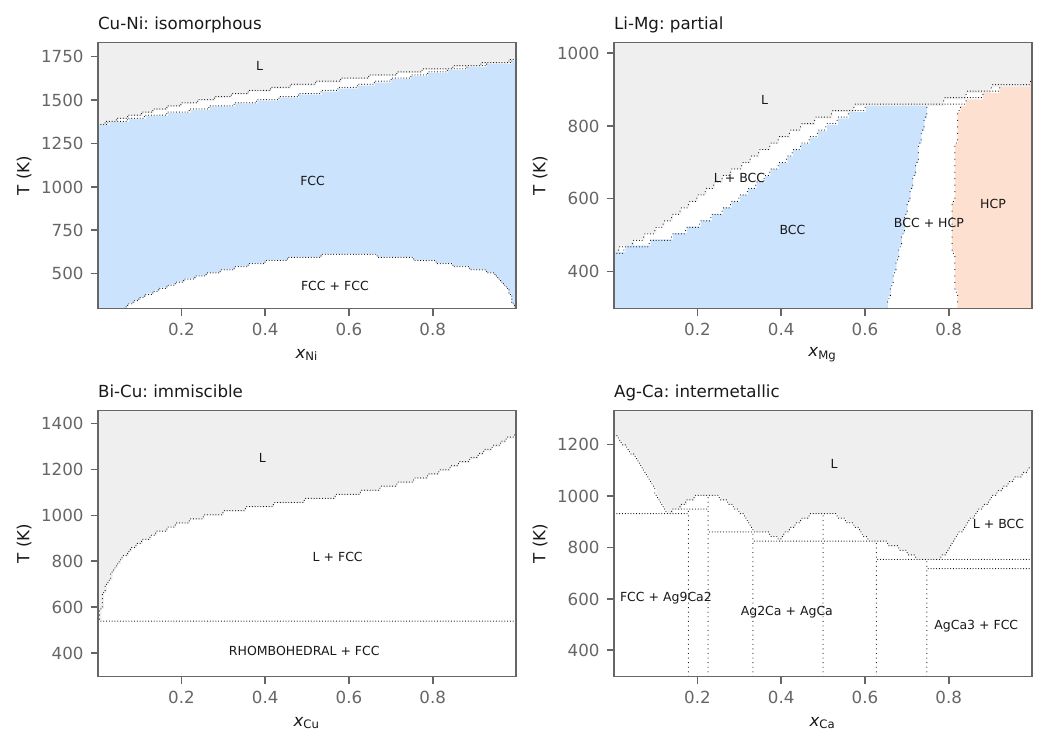}
  \caption{One system per class, drawn from the equilibrium vertex grid (each coloured
           field is a set of coexisting vertices; temperature in K).  Single-label
           exemplars: isomorphous, partial, immiscible and intermetallic, as named in
           the panels.  The low-temperature FCC$+$FCC gap of Cu--Ni is not immiscible under the
           rules of Sec.~\ref{sec:resource}: at $298$~K its Cu-rich side dissolves more than
           $2$~at.\% Ni.}
  \label{fig:benchmark_examples}
\end{figure}

\paragraph*{Label distribution.}
The class counts are $N_{\rm iso}=\ri{\LS/counts/isomorphous}$,
$N_{\rm part}=\ri{\LS/counts/partial}$, $N_{\rm imm}=\ri{\LS/counts/immiscible}$ and
$N_{\rm int}=\ri{\LS/counts/intermetallic}$; $\ri{\LS/cardinality/1}$ systems carry one
label, $\ri{\LS/cardinality/2}$ two and $\ri{\LS/cardinality/3}$ three.  The single-label
counts are $\ri{\LS/single/isomorphous}$, $\ri{\LS/single/partial}$,
$\ri{\LS/single/immiscible}$ and $\ri{\LS/single/intermetallic}$.  Partial solubility
therefore almost always coexists with something else, most often intermediate compounds
($\ri{\LS/cooc/partial+intermetallic}$ partial$+$intermetallic systems, the
terminal-solution-plus-compounds pattern) and less often a low-temperature terminal gap
($\ri{\LS/cooc/partial+immiscible}$ partial$+$immiscible, the Ag--Cu type).  In practice the
partial class asks whether a system with compounds or a gap also has more than $2$~at.\%
terminal solubility, and its $F_1$ should be read that way.
Figure~\ref{fig:benchmark_examples} shows one system per class, and Fig.~S2 all labels as
element-by-element matrices.

\paragraph*{Agreement with the preliminary manual reading.}
A preliminary version of these labels (v1.0, available with the label files), read by eye from diagrams rendered from the same
grids, missed every same-structure solid-state miscibility gap, because the renderer drew two coexisting vertices of one
phase as one field; against it Cohen's $\kappa$ of the algorithmic labels is \KA{isomorphous} (isomorphous),
\KA{partial} (partial), \KA{immiscible} (immiscible) and \KA{intermetallic} (intermetallic), with an exact match of all
four labels for \rp{label_stats/agreement/thr2_T298/v1.0/exact_all4}\% of systems.  The disagreements, which are
systematic, and a six-system manual correction (v1.1) are analysed in Sec.~S1 (Tables~S1, S2); we use the algorithmic
labels (v2.1) throughout and repeat the core comparisons on v1.0 and v1.1 (Sec.~\ref{sec:res_robust}).

\paragraph*{Check against a literature solubility compilation.}
Goodall~\cite{goodall2019} compiled the maximum terminal solubility of each element in the
room-temperature phase of each other from published diagrams, mostly those of the ASM and
Massalski compilations~\cite{massalski1990}, which include experimental and calculated
diagrams; \ri{r2_goodall/n_both} of the labelled systems have both directed values.  Of the \ri{r2_goodall/iso/n_g100} systems with complete mutual solubility in
the compilation, \ri{r2_goodall/iso/n_g100_and_iso} are isomorphous in v2.1.  In the other
\ri{r2_goodall/iso/n_g100_not_iso} (\GoodallIsoMiss) the computed grid has no fully solid
isotherm that is one continuous, disordered solid solution: it shows a
same-structure gap, a two-phase field between different structures or an ordered phase
(Table~S16).  Of these, \ri{r2_goodall/iso/n_g100_not_iso_v1iso} were
isomorphous in the visual reading v1.0, so on these the compilation sides with the manual
labels and the single-isotherm rule is the stricter criterion.  Cu--Pd, listed as completely
soluble, is a case in point of the loader correction above: with its end-member parameters read
as the assessment writes them, the disordered fcc solution spans the whole composition range on
some isotherm (at $900$~K and $x_{\rm Pd}=0.5$ the equilibrium state is disordered) and
Cu--Pd is isomorphous with an ordered intermediate phase, as in v1.0; without the correction an
ordered state was stable up to the liquid.  Ordered states of
order--disorder descriptions occur in $\ri{r2_ord_audit/od_ord/n_systems}$ grids and alone
carry the intermetallic label in $\ri{r2_ord_audit/od_ord/n_inter_only_od}$ systems, all of them
intermetallic in v1.0 as well.  Ordered states of the other models (no
disordered-part hint) alone carry the label in
$\ri{r2_ord_audit/other_ord/n_systems}$ further systems, all intermetallic in v1.0 too except
\OrdOtherNotVone.  The phase-table rule removes the label from the
$\ri{r3_summary/n_ord_not_named}$ systems whose only ordered state is one the compilation does not name
as a compound (\OrdUnnamed, \OrdUnnamedModels{} states); in the other
$\ri{r3_summary/n_ord_named}$ of the $\ri{r3_summary/n_ord_cases}$ systems in which an ordered state alone
carried the label, the compilation names the compound.  In all
$\ri{r2_ord_audit/od_ord/n_hinted_models}$ partitioned models \textsc{pycalphad} applies the disordered part
named in the database, and the ordered contribution vanishes at equal site fractions, as it must
(largest difference $\rn{r2_ord_audit/od_ord/max_abs_dG_equal_sites}$~J/mol over the
$\ri{r2_ord_audit/od_ord/n_checked}$ models); the ordering energies are used as published.  We
have not compared each ordered state with the published diagram of its assessment one by one; the
loader checks and the phase-table rule above remove the defects we could find systematically.  All
\ri{r2_goodall/iso/n_iso_not_g100} isomorphous systems that the compilation does not list as
complete involve a solvent with a solid-state allotropic transformation
(\GoodallSolvents), because the compilation refers to the room-temperature phase of the
solvent.  Over \ri{r2_goodall/sol/n_directed} directed values, the CALPHAD maximum terminal
solubility and the compiled one have a Spearman correlation of \rn{r2_goodall/sol/spearman};
they are within a factor of two of each other for \rp{r2_goodall/sol/frac_within2}\%
(pairs with both values below $0.1$~at.\% counted as matching).  The compilation is not
independent of CALPHAD (it admits calculated diagrams), and this is a check at the level of
the compilation, not of the original experimental reports; a second human reading remains
to be done.

\paragraph*{Threshold and temperature sensitivity.}
Regenerating the labels at $1$, $5$ and $10$~at.\% changes the partial count from
$\ri{label_stats/v2.1_thr1/970/counts/partial}$ to $\ri{label_stats/v2.1_thr5/970/counts/partial}$
and $\ri{label_stats/v2.1_thr10/970/counts/partial}$, and the immiscible count from
$\ri{label_stats/v2.1_thr1/970/counts/immiscible}$ to
$\ri{label_stats/v2.1_thr5/970/counts/immiscible}$ and
$\ri{label_stats/v2.1_thr10/970/counts/immiscible}$; reading immiscibility at half the
lower melting temperature instead of $298$~K lowers the immiscible count to
$\ri{label_stats/v2.1_halfTm/970/counts/immiscible}$ (Table~S1).  The learning results on
the $5$~at.\% and half-$T_m$ variants are in Sec.~\ref{sec:res_robust}.

\begin{figure*}[tp]
  \centering
  \includegraphics[width=\textwidth]{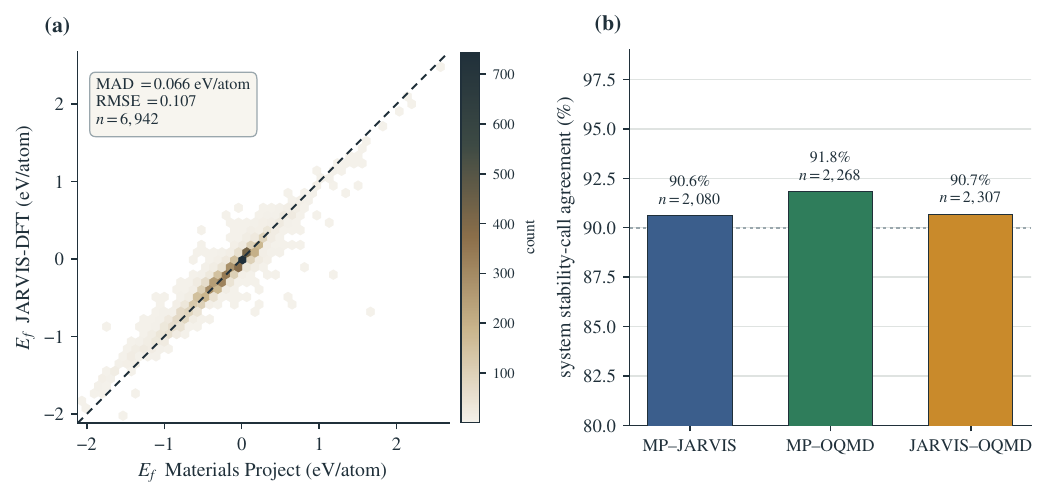}
  \caption{Cross-source DFT agreement.  (a)~Structure-matched formation-energy parity,
           Materials Project versus JARVIS-DFT ($n=\ri{r3_crossverify/JARVIS-MP/n}$; mean absolute difference
           \rn{r3_crossverify/JARVIS-MP/MAD}~eV/atom).  (b)~System-level agreement on the presence of a stable
           compound for the three database pairs.}
  \label{fig:crosssource}
\end{figure*}

\paragraph*{Multi-source DFT database.}
We assembled $127{,}487$ DFT entries for the $2{,}628$ binary systems of $73$ elements
(the benchmark elements without Am, plus Ac, B, Pa, Pm and Tc) from the Materials Project
(MP, $12{,}719$ entries)~\cite{jain2013mp}, OQMD ($103{,}049$)~\cite{saal2013oqmd,kirklin2015oqmd} and
JARVIS-DFT ($11{,}719$)~\cite{choudhary2020jarvis}, keeping provenance on every entry.  At
the system level (does $A$--$B$ host a compound within $1$~meV/atom of its hull?) the
pairwise agreement is \rp{crossverify_3way/system_agreement/MP-JARVIS/agree}--\rp{crossverify_3way/system_agreement/MP-OQMD/agree}\% (Cohen's $\kappa=\rn{crossverify_3way/system_agreement/MP-JARVIS/kappa}$--$\rn{crossverify_3way/system_agreement/MP-OQMD/kappa}$;
Fig.~\ref{fig:crosssource}).  For
structure-matched compounds (same reduced formula and space-group number) the
formation-energy mean absolute difference (MAD) is
\rn{r3_crossverify/JARVIS-MP/MAD}~eV/atom for MP--JARVIS
($n=\ri{r3_crossverify/JARVIS-MP/n}$), \rn{r3_crossverify/MP-OQMD/MAD} for MP--OQMD
($n=\ri{r3_crossverify/MP-OQMD/n}$) and \rn{r3_crossverify/JARVIS-OQMD/MAD} for
JARVIS--OQMD ($n=\ri{r3_crossverify/JARVIS-OQMD/n}$), with medians of
\rn{r3_crossverify/MP-OQMD/median}--\rn{r3_crossverify/JARVIS-MP/median}~eV/atom.  The larger
root-mean-square differences of the OQMD comparisons (\rn{r3_crossverify/MP-OQMD/RMSE} and
\rn{r3_crossverify/JARVIS-OQMD/RMSE}~eV/atom) come from a tail of outliers: $\ri{r3_crossverify/MP-OQMD/n_above_0p5}$
and $\ri{r3_crossverify/JARVIS-OQMD/n_above_0p5}$ matched structures differ by more than $0.5$~eV/atom,
some by tens of eV/atom.  The pooled hull features use every entry, unfiltered.  Removing each entry
whose formation energy differs by more than $0.5$~eV/atom from the median of the other databases for the
same structure ($\ri{prim_outliers/outliers/n_dropped}$ entries) changes the hull gain on MAGPIE by
\Gd{prim_outliers/outliers/MAGPIE: filtered - unfiltered} \Gy{prim_outliers/outliers/MAGPIE: filtered - unfiltered}
(three seeds; Sec.~S4).  The filter was defined after the primary inputs were fixed, so the unfiltered
features stay the primary ones.  The filter leaves the comparison of the two hull models,
MAGPIE$+$hull minus COMPASS-9$+$hull, nearly unchanged: with the same three seeds it is \Gd{prim_outliers/outliers/MAGPIE+hull - COMPASS-9+hull: unfiltered}
(dyadic \Gy{prim_outliers/outliers/MAGPIE+hull - COMPASS-9+hull: unfiltered}) unfiltered and
\Gd{prim_outliers/outliers/MAGPIE+hull - COMPASS-9+hull: filtered} (\Gy{prim_outliers/outliers/MAGPIE+hull - COMPASS-9+hull: filtered})
filtered.  This test reaches only structures computed by at least two databases
($\ri{prim_outliers/outliers/n_matched}$ of $\ri{prim_outliers/outliers/n_entries}$ entries).  As a post hoc
screen, $\ri{r3_implausible/n_implausible}$ entries have $|E_f|>\rn{r3_implausible/limit_eV}$~eV/atom,
\rp{r3_implausible/frac_implausible_positive}\% of them positive (unstable OQMD prototypes, which enter
only the mean formation energy); such an entry sets the minimum formation energy in
$\ri{r3_implausible/n_labelled_systems_min_set_by_implausible}$ labelled systems (Eu--Sn, from one JARVIS
entry, and Sr--Te, where the three databases agree).  The differences reflect functionals,
energy corrections, magnetic settings and relaxation protocols, which we do not reconcile.

\section{Representations and protocol}\label{sec:methods}

\paragraph*{Composition statistics.}
MAGPIE~\cite{ward2016general} takes $22$ tabulated elemental properties and reduces each to
six statistics over the two constituents at the equiatomic composition, giving $132$
columns (generated with \textsc{matminer}~\cite{ward2018matminer}).  At $x=1/2$ these carry
$44$ distinct values per system; we keep the published representation.

\paragraph*{Classical baselines.}
(i)~The fixed Hume--Rothery rule classifies a pair as intermetallic if
$|\chi_A-\chi_B|>0.4$ (Allred--Rochow~\cite{allred1958}), otherwise as immiscible if the
size mismatch exceeds $15\%$, otherwise as isomorphous; it cannot express the partial class.
We report the mismatch both relative to the pair mean, $|r_A-r_B|/(r_A+r_B)>0.075$, and
relative to the smaller (solvent) radius, $|r_A-r_B|/\min(r_A,r_B)>0.15$, the classical
form, with the radii $r_0$ defined below.  (ii)~Two electron-count models with two features
each (mean and absolute difference): the Hume--Rothery electron-per-atom ratio $e/a$, counting
$s$ and $p$ electrons only (Cu $1$, Zn $2$, Al $3$)~\cite{mizutani2011}, and the
valence-electron concentration VEC $=n_s+n_p+n_d$ (Cu $11$, Ni $10$), both from free-atom
configurations (Mg $2$; Zn, Cd, Hg $12$ in VEC).  (iii)~The Miedema model: the
equiatomic chemical formation enthalpy $\Delta H_{\rm chem}$ from the de~Boer
parameters~\cite{deboer1988} (work-function-like electronegativity $\phi^\ast$, boundary
electron density $n_{\rm ws}$, molar volume; the ordered-compound surface concentration with
$\gamma=8$; the hybridisation term $R/P$ for transition-metal/$p$-element pairs; the
transformation enthalpies of Si and Ge), together with $|\Delta\phi^\ast|$ and
$|\Delta n_{\rm ws}^{1/3}|$.  It is defined for $\ri{prim_sets/sets/Miedema/n}$ pairs (no
parameters for Np and Te).  The Miedema parameters were themselves adjusted to separate
compound-forming from non-forming binaries, so this baseline is partly in-sample for the
intermetallic class.  (iv)~Trivial references: always predicting the majority value of
each class, and random prediction at the class prevalence.

\paragraph*{Per-system DFT stability (hull).}
Six features pooled over the three databases: minimum and mean formation energy, minimum
distance above the hull, number of entries within $1$~meV/atom of the hull, a
has-stable-compound flag, and maximum bulk modulus.  Missing values (the bulk modulus for
$\ri{prim_ctl/controls/n_entries_summary/bulk_missing}$ systems) are left missing.

\paragraph*{COMPASS descriptors.}
COMPASS-9 consists of nine closed-form functions of per-element quantities
(Table~\ref{tab:descriptors}; per-element values in Appendix~\ref{app:elements}).  The inputs are:
\begin{itemize}
\item Orbital energies $\varepsilon_l$: occupied-PDOS centroids of PAW-PBE~\cite{pbe1996}
  isolated atoms (VASP~\cite{kresse1996,kresse1999,blochl1994}, $15$~\AA\ cubic cell,
  $\Gamma$ point, plane-wave cutoff $E_{\rm max}$ of the potential, Gaussian smearing of $0.01$~eV,
  spin-polarised except Sr and Ba, which were run without polarisation), aligned to the vacuum level: each centroid has the planar average
  of the electrostatic (Hartree plus ionic) potential on the cell faces subtracted.  The
  offset is small and well defined: $\rn{align_gates/vvac15_min_68}$--$\rn{align_gates/vvac15_max_68}$~eV
  across the $\ri{align_gates/n_elements_68}$ elements of Table~S3, uniform to $0.01$~eV over the three faces, and scaling as
  $L^{-3}$ with the cell edge $L$ between $15$ and $20$~\AA.  The isolated-atom
  self-consistent field does not always converge to a unique state: rerunning the same
  inputs changes an occupied centroid by more than $0.02$~eV for
  $\ri{align_gates/gate1_fail_68}$ of these $\ri{align_gates/gate1_n_68}$ elements (eight lanthanides, Th, Np, Pu, Fe, Ni,
  Os, Ir, Al and Si; at most \rn{align_gates/gate1_max_68}~eV).  We therefore keep the original
  centroids (for $\ri{encut/n_low}$ atoms whose original run used a cutoff below $E_{\rm max}$,
  the recomputed ones; Sec.~S2), subtract the vacuum level of the same $15$~\AA\ cell, and quantify this state
  sensitivity in Sec.~\ref{sec:res_robust}.  Per-element POTCARs, dominant orbitals,
  centroids and offsets are tabulated in Table~S3, and every valence level with its occupation and the
  spin setting in Table~S15.
\item $\varepsilon_X$ is the dominant orbital of atom $X$, chosen by the priority $d>p>s$
  among occupied valence shells ($f$ never taken); a variant using the highest occupied
  level is reported in Sec.~\ref{sec:res_robust}.
\item Valence vectors $\bm v_X=[n_s,n_p,n_d,n_f]$ are free-atom configurations, with three
  conventions stated once: the filled $d$ shells of Zn, Cd and Hg are treated as core for
  all three; Mg is $(2,0,0,0)$; and lanthanides and actinides with no $d$ electron in the
  free atom carry $n_d=0$ (La, Ce, Gd, Lu, Th, U and Np carry their free-atom $d$ electrons).
\item Radii: one set, the experimental Wigner--Seitz radius
  $r_0=(3\Omega/4\pi)^{1/3}$ from the experimental elemental molar volume $\Omega$ (as tabulated in
  pymatgen~\cite{ong2013pymatgen}), which matches
  Harrison's $r_0$ to $0.01$~\AA\ for the $d$ and $f$ metals.  The bond length is
  $d=0.905\,(r_{0A}+r_{0B})$, the mean of the two fcc nearest-neighbour distances
  ($1.809\,r_0$).
\item $d$-state radii: Harrison's Solid State Table values~\cite{harrison1989}; for the
  $d$-dominant lanthanides and actinides (La, Ce, Gd, Th, U, Np), which the table does not
  list, $r_d=(r_d/r_0)_{\rm Lu}\,r_0$, with Lu, the one lanthanide the table lists, as reference.
\end{itemize}
The coupling $D_5=|H_{AB}|$ follows Harrison's scaling for the channel fixed by the two
dominant orbitals: $|\eta|\hbar^2/(m d^2)$ for $ss$, $sp$, $pp$;
$|\eta_{ld}|\hbar^2 r_d^{3/2}/(m d^{7/2})$ for $sd$, $pd$, with $r_d$ of the $d$-dominant
partner; and $|\eta_{dd}|\hbar^2 r_{dA}^{3/2}r_{dB}^{3/2}/(m d^5)$ for $dd$ ($\sigma$
couplings only, $|\eta|=1.32$, $1.42$, $2.22$, $3.16$, $2.95$ and $16.2$ for $ss$, $sp$,
$pp$, $sd$, $pd$ and $dd$).  The level offset $D_1$ that enters $D_6$ is taken from the PBE
eigenvalues, not from Harrison's tabulated term values, with which his universal
parameters were constructed; we have not tested the term values, and the two scales differ.
$D_5$ and $D_6$ are defined for every pair.  $D_6$ keeps a
fixed bond occupancy $n_b=1/2$: it is a two-level coupling energy, not a band-filling
cohesion model.  $D_4$, the cosine of raw occupation vectors, is dominated by the largest
shell and acts mainly as a block indicator.  $D_{13}$ uses the IUPAC group, with the
lanthanides and actinides placed in group~$3$; a variant replaces it by the Mendeleev-number
distance.  The preliminary version of these descriptors (v1) differed in the following respects, each
corrected here and quantified in a ladder of single changes (Table~S4): $d$-state radii
$1.15$--$1.49$ times Harrison's values, with $r_0$ used for the $f$ block; for $sd$ and $pd$
pairs the $r_d$ of the alphabetically first element; metallic radii from mixed sources; the filled $d$ shells of Zn, Cd and Hg counted as valence;
$f$-element valence vectors with a $d$ electron where the free atom has none; a
signed $D_7$; and unaligned eigenvalues, Mg with $n_p=1$, and $22$ pairs with no
$D_5$, $D_6$.

\begin{table}[tb]
  \caption{COMPASS-9.  $\varepsilon$: vacuum-aligned dominant-orbital centroid; $\bm v$:
           valence-occupation vector; $H_{AB}$: Harrison $\sigma$ coupling; $r_0$:
           Wigner--Seitz radius; $\chi$: Allred--Rochow electronegativity.  The per-element
           DFT bonding quantities $D_9$--$D_{12}$ (integrated crystal orbital Hamilton population
           $|{\rm ICOHP}|$~\cite{dronskowski1993}, bond index ICOBI~\cite{muller2021cobi}) are not part of
           COMPASS-9 and enter only the control of Sec.~\ref{sec:res_hull}.}
  \label{tab:descriptors}
  \small
  \begin{ruledtabular}
  \begin{tabular}{cll}
    & definition & quantity \\ \colrule
    $D_1$ & $|\varepsilon_A-\varepsilon_B|$ & dominant-level offset \\
    $D_2$ & $\langle|\varepsilon_l^A-\varepsilon_{l'}^B|\rangle_{n_l n_{l'}}$ & weighted offset \\
    $D_3$ & $\tfrac12(\varepsilon_A+\varepsilon_B)$ & mean orbital energy \\
    $D_4$ & $\cos(\bm v_A,\bm v_B)$ & valence-shell similarity \\
    $D_5$ & $|H_{AB}|$ & Harrison coupling \\
    $D_6$ & $n_b|H_{AB}|^2/\sqrt{D_1^2+4|H_{AB}|^2}$ & two-level coupling energy \\
    $D_7$ & $|r_{0A}-r_{0B}|/(r_{0A}+r_{0B})$ & size mismatch \\
    $D_8$ & $|\chi_A-\chi_B|$ & electronegativity difference \\
    $D_{13}$ & $|{\rm group}(A)-{\rm group}(B)|$ & group distance \\
  \end{tabular}
  \end{ruledtabular}
\end{table}

\paragraph*{Learner and validation.}
Each class is learned as a one-vs-rest problem by XGBoost~\cite{chen2016xgboost} ($300$
trees, depth $5$, learning rate $0.08$, subsample $0.85$, column sample $0.85$, or $1$ for
sets of at most three features so that the two-feature baselines are not truncated).
Leave-one-element-out (LOEO) validation has one fold per element; each pair is held out in
the folds of both its elements, and its score is the mean of the two held-out
probabilities.  Every partner element still appears in training, so LOEO tests
interpolation across the periodic table; a leave-one-family-out test is reported in
Sec.~\ref{sec:res_robust}.  Probabilities are averaged over ten seeds, and the seed
standard deviation of the macro-$F_1$ (at most \rn{prim_sets/sets/hull only/seed_sd}, for the hull-only set; Table~\ref{tab:truthtable}) is reported beside the bootstrap intervals.  Stratified five-fold scores are
given for comparison.

\paragraph*{Metrics and intervals.}
The headline metric is the macro-$F_1$ of the four classes at a $0.5$ threshold; we also
report ROC-AUC, exact match, and the rates of empty and forbidden (isomorphous plus partial)
label sets.  Two cluster bootstraps resample the fixed out-of-fold predictions ($2000$
resamples): an element-cluster bootstrap (each pair assigned to the cluster of its
alphabetically later element) and a dyadic bootstrap that resamples elements and weights
each pair by the product of its two elements' multiplicities, which accounts for both
elements a pair shares with others and is the more conservative of the two.  Differences
are paired.  Three comparisons are designated primary, the ones the three questions of
Sec.~\ref{sec:intro} turn on: the hull gain on MAGPIE, COMPASS-9 against Miedema, and
MAGPIE$+$hull against COMPASS-9$+$hull.  They were designated after the first results on
these data, not before, so they are a reading aid, not a pre-registration.  For these we give
Bonferroni-adjusted ($98.3\%$) intervals; all other intervals are descriptive.  Unless labelled
otherwise, a bracketed interval after a difference is the dyadic $95\%$ interval.

\section{Results}\label{sec:results}

\subsection{Composition statistics and classical rules}\label{sec:res_complete}

Table~\ref{tab:truthtable} places every representation on one footing and
Table~\ref{tab:paired} gives the paired differences.  The trivial references set the
floor: always predicting the majority value gives \rn{prim_sets/trivial/always_majority/macro}
and random prediction at the class prevalence an expected
\rn{prim_sets/trivial/random_at_prevalence_expected_F1/macro}.  The fixed Hume--Rothery
rule (\rn{prim_sets/hume_rothery/pair_mean_15pct/macro} with the pair-mean form,
\rn{prim_sets/hume_rothery/solvent_15pct/macro} with the solvent form) and the $e/a$ model
(\Fm{e/a (s+p)}) fall at or below the prevalence reference, VEC (\Fm{VEC}) is above it, and
the Miedema model (\Fm{Miedema}) is the strongest classical baseline.  MAGPIE reaches
\Fm{MAGPIE}~\Fci{MAGPIE}, ahead of Miedema by \Pd{MAGPIE - Miedema} (dyadic
\Py{MAGPIE - Miedema}).  Per class, compound formation is the easiest class for every
learned representation; the partial class is the hardest for MAGPIE and MAGPIE$+$hull,
while for Miedema the isomorphous class is weakest (\Fpc{Miedema}{0}).

\begin{table*}[tb]
  \caption{Comparison table.  Per-class and macro-$F_1$ under LOEO (two-fold average, ten
           seeds) on the $\ri{prim_sets/N}$ systems (Miedema rows: the
           $\ri{prim_sets/sets/Miedema/n}$ parametrised systems), the element-cluster $95\%$
           interval, the seed standard deviation, stratified five-fold macro-$F_1$ and macro
           ROC-AUC.  Fixed rules and trivial references are
           not learned.}
  \label{tab:truthtable}
  \begin{ruledtabular}
  \small
  \setlength{\tabcolsep}{2.4pt}
  \begin{tabular}{lccccccccc}
    Method & Iso & Part & Imm & Int & Macro & $95\%$ CI & s.d. & 5-fold & ROC \\
    \colrule
    always majority & -- & -- & -- & -- & \rn{prim_sets/trivial/always_majority/macro} & & & & \\
    prevalence (expected) & -- & -- & -- & -- & \rn{prim_sets/trivial/random_at_prevalence_expected_F1/macro} & & & & \\
    Hume--Rothery (pair mean) & \rn{prim_sets/hume_rothery/pair_mean_15pct/per_class/0} & \rn{prim_sets/hume_rothery/pair_mean_15pct/per_class/1} & \rn{prim_sets/hume_rothery/pair_mean_15pct/per_class/2} & \rn{prim_sets/hume_rothery/pair_mean_15pct/per_class/3} & \rn{prim_sets/hume_rothery/pair_mean_15pct/macro} & & & & \\
    Hume--Rothery (solvent) & \rn{prim_sets/hume_rothery/solvent_15pct/per_class/0} & \rn{prim_sets/hume_rothery/solvent_15pct/per_class/1} & \rn{prim_sets/hume_rothery/solvent_15pct/per_class/2} & \rn{prim_sets/hume_rothery/solvent_15pct/per_class/3} & \rn{prim_sets/hume_rothery/solvent_15pct/macro} & & & & \\
    $e/a$ ($s+p$) & 0.000 & 0.330 & 0.139 & 0.818 & \textbf{0.322} & [0.280,\,0.364] & 0.005 & 0.340 & 0.621 \\
    VEC & 0.392 & 0.549 & 0.346 & 0.795 & \textbf{0.521} & [0.456,\,0.575] & 0.002 & 0.541 & 0.740 \\
    Miedema & 0.480 & 0.640 & 0.784 & 0.923 & \textbf{0.707} & [0.674,\,0.737] & 0.003 & 0.728 & 0.894 \\
    COMPASS-9 & 0.659 & 0.641 & 0.595 & 0.871 & \textbf{0.692} & [0.649,\,0.727] & 0.005 & 0.720 & 0.874 \\
    MAGPIE & 0.773 & 0.723 & 0.737 & 0.927 & \textbf{0.790} & [0.757,\,0.816] & 0.005 & 0.818 & 0.934 \\
    hull only & 0.239 & 0.572 & 0.785 & 0.911 & \textbf{0.627} & [0.590,\,0.660] & 0.005 & 0.657 & 0.862 \\
    Miedema$+$hull & 0.506 & 0.687 & 0.837 & 0.931 & \textbf{0.740} & [0.711,\,0.766] & 0.003 & 0.759 & 0.923 \\
    COMPASS-9$+$hull & 0.706 & 0.704 & 0.820 & 0.927 & \textbf{0.789} & [0.753,\,0.821] & 0.003 & 0.814 & 0.934 \\
    MAGPIE$+$hull & 0.787 & 0.745 & 0.841 & 0.947 & \textbf{0.830} & [0.804,\,0.853] & 0.002 & 0.848 & 0.949 \\
    COMPASS-9$+$MAGPIE$+$hull & 0.776 & 0.741 & 0.842 & 0.944 & \textbf{0.826} & [0.797,\,0.851] & 0.003 & 0.849 & 0.950 \\

  \end{tabular}
  \end{ruledtabular}
\end{table*}

\begin{table*}[tb]
  \caption{Paired differences in LOEO macro-$F_1$ (row label: first minus second set),
           with the element-cluster and dyadic $95\%$ intervals and the paired ROC-AUC
           difference.  Rows marked $^\ast$ are the designated primary comparisons; their
           Bonferroni-adjusted ($98.3\%$) dyadic intervals are given in the text.  C-9:
           COMPASS-9; M: MAGPIE; Mied.: Miedema.}
  \label{tab:paired}
  \begin{ruledtabular}
  \small
  \setlength{\tabcolsep}{2pt}
  \begin{tabular}{lcccc}
    Comparison & $\Delta F_1$ & cluster CI & dyadic CI & $\Delta$ROC \\
    \colrule
    VEC $-$ $e/a$ & $+$0.199 & [$+$0.119,\,$+$0.269] & [$+$0.062,\,$+$0.317] & $+$0.119 \\
    Mied. $-$ VEC & $+$0.178 & [$+$0.111,\,$+$0.255] & [$+$0.053,\,$+$0.314] & $+$0.147 \\
    C-9 $-$ Mied.$^\ast$ & $-$0.009 & [$-$0.045,\,$+$0.024] & [$-$0.067,\,$+$0.052] & $-$0.017 \\
    M $-$ Mied. & $+$0.085 & [$+$0.052,\,$+$0.116] & [$+$0.024,\,$+$0.151] & $+$0.041 \\
    M $-$ C-9 & $+$0.098 & [$+$0.071,\,$+$0.129] & [$+$0.048,\,$+$0.150] & $+$0.060 \\
    M$+$hull $-$ M$^\ast$ & $+$0.040 & [$+$0.021,\,$+$0.061] & [$+$0.009,\,$+$0.075] & $+$0.016 \\
    C-9$+$hull $-$ C-9 & $+$0.098 & [$+$0.070,\,$+$0.129] & [$+$0.048,\,$+$0.143] & $+$0.060 \\
    Mied.$+$hull $-$ Mied. & $+$0.034 & [$+$0.007,\,$+$0.059] & [$-$0.020,\,$+$0.088] & $+$0.029 \\
    C-9$+$hull $-$ Mied.$+$hull & $+$0.053 & [$+$0.029,\,$+$0.080] & [$+$0.007,\,$+$0.101] & $+$0.013 \\
    M$+$hull $-$ C-9$+$hull$^\ast$ & $+$0.041 & [$+$0.022,\,$+$0.061] & [$+$0.006,\,$+$0.082] & $+$0.015 \\
    C$+$M$+$hull $-$ M$+$hull & $-$0.004 & [$-$0.020,\,$+$0.010] & [$-$0.033,\,$+$0.023] & $+$0.001 \\
    C-9$+$hull $-$ hull only & $+$0.162 & [$+$0.131,\,$+$0.196] & [$+$0.111,\,$+$0.220] & $+$0.072 \\

  \end{tabular}
  \end{ruledtabular}
\end{table*}

\paragraph*{Error structure.}
The one-vs-rest design can output forbidden or empty label sets.  For MAGPIE$+$hull,
\rp{prim_sets/sets/MAGPIE+hull/multilabel/infeasible_iso_partial}\% of systems receive the
forbidden isomorphous$+$partial combination and
\rp{prim_sets/sets/MAGPIE+hull/multilabel/empty}\% an empty set; the exact match is
\rp{prim_sets/sets/MAGPIE+hull/multilabel/exact}\%.  We report these rates rather than
enforce the constraint, since enforcing it would change the per-class scores the
comparisons rest on.

\subsection{Per-system convex-hull stability}\label{sec:res_hull}

Adding the six hull features to MAGPIE raises macro-$F_1$ to \Fm{MAGPIE+hull}, a gain of
\Pd{MAGPIE+hull - MAGPIE}, cluster \Pc{MAGPIE+hull - MAGPIE} and dyadic
\Py{MAGPIE+hull - MAGPIE}; as a primary comparison its Bonferroni-adjusted dyadic interval
is $[\rs{r2_primary/primary/MAGPIE+hull - MAGPIE/dyadic_ci_bonf/0},
\rs{r2_primary/primary/MAGPIE+hull - MAGPIE/dyadic_ci_bonf/1}]$.  The hull features alone
reach only \Fm{hull only}.  Per class (element-cluster intervals) the gain is resolved for the immiscible
($\rs{prim_sets/paired/MAGPIE+hull - MAGPIE/per_class_delta/2}$
$[\rs{prim_sets/paired/MAGPIE+hull - MAGPIE/per_class_ci95/2/0},\rs{prim_sets/paired/MAGPIE+hull - MAGPIE/per_class_ci95/2/1}]$),
partial ($\rs{prim_sets/paired/MAGPIE+hull - MAGPIE/per_class_delta/1}$
$[\rs{prim_sets/paired/MAGPIE+hull - MAGPIE/per_class_ci95/1/0},\rs{prim_sets/paired/MAGPIE+hull - MAGPIE/per_class_ci95/1/1}]$)
and intermetallic ($\rs{prim_sets/paired/MAGPIE+hull - MAGPIE/per_class_delta/3}$
$[\rs{prim_sets/paired/MAGPIE+hull - MAGPIE/per_class_ci95/3/0},\rs{prim_sets/paired/MAGPIE+hull - MAGPIE/per_class_ci95/3/1}]$)
classes and not for the isomorphous class.  Most of the gain is in the immiscible class:
the hull tells a model that a pair has no stable compound, which a two-phase field between
terminal solutions requires.

\begin{figure}[tbp]
  \centering
  \includegraphics[width=\columnwidth]{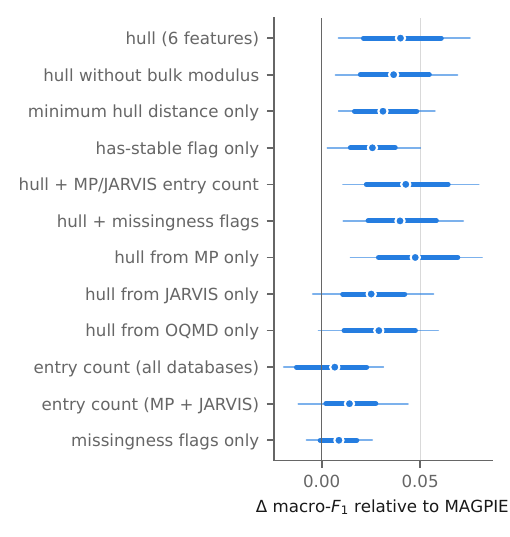}
  \caption{The hull gain and its controls.  Paired change in LOEO macro-$F_1$ relative to
           MAGPIE for the hull features and for each control; bars give the
           element-cluster and (thin) dyadic $95\%$ intervals.  Single-database rows use
           three seeds, the others ten.}
  \label{fig:hull}
\end{figure}

\paragraph*{Controls.}
Four controls test whether the gain reflects stability physics or how heavily a system
has been studied (Fig.~\ref{fig:hull}).  (i)~The number of DFT entries per system (median
$\ri{prim_ctl/controls/n_entries_summary/all/1}$, 5th to 95th percentile
$\ri{prim_ctl/controls/n_entries_summary/all/0}$--$\ri{prim_ctl/controls/n_entries_summary/all/2}$) is dominated by OQMD
prototype decorations, which exist for every pair; adding it to MAGPIE gives
\Gd{\Ct{MAGPIE+n_entries(all)}} \Gy{\Ct{MAGPIE+n_entries(all)}}.  The number of MP and
JARVIS entries, which tracks experimentally reported structures more closely (median
$\ri{prim_ctl/controls/n_entries_summary/mp_jarvis/1}$), gives
\Gd{\Ct{MAGPIE+n_entries(MP+JARVIS)}} \Gy{\Ct{MAGPIE+n_entries(MP+JARVIS)}}, and the hull gain
with this count included is \Gd{\Ct{MAGPIE+hull+n_entries(MP+JARVIS)}}; measured against
MAGPIE plus the count, i.e.\ conditional on it, the hull adds
\Gd{prim_icsd/mp_jarvis/hull gain given n_entries(MP+JARVIS)}
\Gy{prim_icsd/mp_jarvis/hull gain given n_entries(MP+JARVIS)}.  The number of distinct ICSD
structures among the OQMD entries of a pair could be harvested for
$\ri{prim_icsd/n_covered}$ systems (not the other $\ri{prim_icsd/n_missing}$; intermetallic share
\rp{prim_icsd/class_share/uncovered/intermetallic}\% among these and
\rp{prim_icsd/class_share/covered/intermetallic}\% among the covered systems, so this control is trained and scored on
the covered subset only; Table~S17).  It adds
\Gd{prim_icsd/controls/MAGPIE+n_icsd} \Gy{prim_icsd/controls/MAGPIE+n_icsd} by itself, and the
hull adds \Gd{prim_icsd/controls/hull gain given n_icsd} \Gy{prim_icsd/controls/hull gain given n_icsd}
on top of it (\Gd{prim_icsd/controls/hull gain} without it on the same subset).  These counts
are not pure study-bias proxies: a reported structure is a reported compound, and a non-zero
ICSD count coincides with the intermetallic label for
\rp{prim_icsd/frac_icsd_pos_eq_intermetallic}\% of the covered systems and with the hull's own
has-stable flag for \rp{prim_icsd/frac_icsd_pos_eq_has_stable}\%, so conditioning on it removes
stability information as well as attention bias.  Measured against composition
plus either count the hull gain is smaller than against composition alone; the intervals above
give its resolution.  (ii)~Missingness
indicators alone give \Gd{\Ct{MAGPIE+missingness}} \Gy{\Ct{MAGPIE+missingness}}.  (iii)~Dropping the bulk modulus,
the column with most missing values, leaves \Gd{\Ct{MAGPIE+hull(no bulk)}}
\Gy{\Ct{MAGPIE+hull(no bulk)}}.  (iv)~The minimum hull distance alone gives
\Gd{\Ct{MAGPIE+min_hull only}} \Gy{\Ct{MAGPIE+min_hull only}} and the has-stable flag alone
\Gd{\Ct{MAGPIE+has_stable only}} \Gy{\Ct{MAGPIE+has_stable only}}.  Stratified by assessment year, the gain is
\Gd{prim_sets/year/assessed before 2005/magpie_hull_gain} for the
$\ri{prim_sets/year/assessed before 2005/n}$ systems assessed before 2005, when ab initio
input to assessments was rare, and \Gd{prim_sets/year/assessed 2005 or later/magpie_hull_gain}
for the others (element-cluster intervals \Gc{prim_sets/year/assessed before 2005/magpie_hull_gain}
and \Gc{prim_sets/year/assessed 2005 or later/magpie_hull_gain}, dyadic
\Gy{prim_sets/year/assessed before 2005/magpie_hull_gain} and
\Gy{prim_sets/year/assessed 2005 or later/magpie_hull_gain}).  A gain of similar size in the older
assessments is consistent with the gain not being an artefact of assessments fitted to DFT, but the
strata are too small to establish this.
Rebuilt from each database alone, the hull adds \Gd{prim_extra/multisource/MP/MAGPIE: gain}
(MP), \Gd{prim_extra/multisource/JARVIS/MAGPIE: gain} (JARVIS) and
\Gd{prim_extra/multisource/OQMD/MAGPIE: gain} (OQMD) to MAGPIE, resolved under the dyadic
bootstrap for MP (\Gy{prim_extra/multisource/MP/MAGPIE: gain}) and not for JARVIS
(\Gy{prim_extra/multisource/JARVIS/MAGPIE: gain}) or OQMD (\Gy{prim_extra/multisource/OQMD/MAGPIE: gain}; Table~S5).

\paragraph*{Per-element versus per-system DFT.}
The per-element LOBSTER bond strength and bond order of the elemental solids (geometric mean and
absolute difference of $|{\rm ICOHP}|$ and of ICOBI over the two elements, $D_9$--$D_{12}$; Sec.~S9 and
Table~S12) are available for $\ri{r3_summary/bonding/n_elements}$ elements.  They are functions of element
identity and so are expected to be largely redundant with any elemental representation.  On the
$\ri{prim_d912/d912/n_covered}$ systems with both elements covered, with every model trained and scored on
these systems only, they change MAGPIE by \Gd{prim_d912/d912/D9-D12 on MAGPIE}
(dyadic \Gy{prim_d912/d912/D9-D12 on MAGPIE}) and COMPASS-9 by \Gd{prim_d912/d912/D9-D12 on COMPASS-9}
(dyadic \Gy{prim_d912/d912/D9-D12 on COMPASS-9}), while the hull adds
\Gd{prim_d912/d912/hull on MAGPIE} \Gy{prim_d912/d912/hull on MAGPIE} to MAGPIE and
\Gd{prim_d912/d912/hull on COMPASS-9} \Gy{prim_d912/d912/hull on COMPASS-9} to COMPASS-9 on the same
systems.  The contrast that matters is therefore between elemental and pair-specific information: of
the two DFT quantities tested, the pair-specific hull adds more on both representations, and it is
the only one resolved under the dyadic bootstrap.

\subsection{COMPASS descriptors}\label{sec:res_compass}

\paragraph*{Accuracy.}
COMPASS-9 reaches \Fm{COMPASS-9}~\Fci{COMPASS-9}.  On the Miedema pairs it differs from the
Miedema model by \Pd{COMPASS-9 - Miedema}, dyadic \Py{COMPASS-9 - Miedema}
(Bonferroni-adjusted $[\rs{r2_primary/primary/COMPASS-9 - Miedema/dyadic_ci_bonf/0},
\rs{r2_primary/primary/COMPASS-9 - Miedema/dyadic_ci_bonf/1}]$): the difference is not resolved,
and the interval does not exclude differences of several hundredths in either direction.  The
two models reach similar scores for different reasons.  COMPASS-9 is better on the isomorphous class
($\rs{prim_sets/paired/COMPASS-9 - Miedema/per_class_delta/0}$
$[\rs{prim_sets/paired/COMPASS-9 - Miedema/per_class_ci95/0/0},\rs{prim_sets/paired/COMPASS-9 - Miedema/per_class_ci95/0/1}]$),
where group distance and size decide, and worse on the immiscible
($\rs{prim_sets/paired/COMPASS-9 - Miedema/per_class_delta/2}$) and intermetallic
($\rs{prim_sets/paired/COMPASS-9 - Miedema/per_class_delta/3}$) classes, where the sign of
a formation enthalpy decides.  MAGPIE exceeds COMPASS-9 by
\Pd{MAGPIE - COMPASS-9} \Py{MAGPIE - COMPASS-9}, and a nine-column MAGPIE subset selected
by gain inside each LOEO training fold reaches \rn{prim_mag/magpie9_infold/macro} (five seeds),
\Gd{prim_mag/magpie9_infold} above COMPASS-9 (dyadic \Gy{prim_mag/magpie9_infold}): nine
tabulated columns do better than the nine COMPASS descriptors.

\paragraph*{Which descriptors carry the signal.}
Table~\ref{tab:ablation} removes descriptor blocks.  On COMPASS-9 alone, removing the
orbital-energy and coupling block ($D_1$--$D_3$, $D_5$, $D_6$) jointly costs
\Gd{\Ab{COMPASS-9 -[orbital D1-D3,D5,D6]}}, dyadic \Gy{\Ab{COMPASS-9 -[orbital D1-D3,D5,D6]}}:
the block carries information that the remaining descriptors (valence similarity, size,
electronegativity, group) do not.  Neither part of it is resolved under the dyadic bootstrap
when removed alone (energies \Gd{\Ab{COMPASS-9 -[D1-D3]}}, couplings
\Gd{\Ab{COMPASS-9 -[D5-D6]}}), so the information is shared between them.  Once the hull is
present the same block has no resolved contribution: removing it from COMPASS-9$+$hull costs
\Gd{\Ab{COMPASS-9+hull -[orbital D1-D3,D5,D6]}} (cluster \Gc{\Ab{COMPASS-9+hull -[orbital D1-D3,D5,D6]}}, dyadic \Gy{\Ab{COMPASS-9+hull -[orbital D1-D3,D5,D6]}}),
a point estimate of the same size as the costs of $D_7$ and $D_4$ below, but with intervals that reach zero.
This is consistent with the orbital energies supplying, in this benchmark, information that the
per-system hull supplies more directly (the tendency to form, or not to form, stable compounds); we
have not tested it further.  With the hull present, removing the valence
similarity $D_4$ (\Gd{\Ab{COMPASS-9+hull -[D4]}}, cluster \Gc{\Ab{COMPASS-9+hull -[D4]}})
still costs accuracy under the element-cluster bootstrap, though not under the dyadic one, and
removing the size mismatch $D_7$ (\Gd{\Ab{COMPASS-9+hull -[D7]}}, cluster \Gc{\Ab{COMPASS-9+hull -[D7]}})
is resolved under neither.  Replacing the group distance by the Mendeleev-number distance changes COMPASS-9 by
\Gd{\Ab{D13 -> |dMendeleev|}}, and adding the Mendeleev distance to it gives
\Gd{\Ab{COMPASS-9 + |dMendeleev|}}.

\begin{table*}[tb]
  \caption{Block ablation of COMPASS-9 with and without the hull: paired change in LOEO
           macro-$F_1$ on removing each block, with element-cluster and dyadic $95\%$
           intervals.}
  \label{tab:ablation}
  \begin{ruledtabular}
  \small
  \setlength{\tabcolsep}{2pt}
  \begin{tabular}{lccc}
    Removed & $\Delta F_1$ & cluster CI & dyadic CI \\
    \colrule
    \emph{from COMPASS-9} & & & \\
    $D_1$--$D_3$, $D_5$, $D_6$ (orbital) & $-$0.085 & [$-$0.127,\,$-$0.042] & [$-$0.150,\,$-$0.025] \\
    $D_1$--$D_3$ & $-$0.030 & [$-$0.056,\,$-$0.002] & [$-$0.076,\,$+$0.018] \\
    $D_5$, $D_6$ & $-$0.027 & [$-$0.047,\,$-$0.008] & [$-$0.063,\,$+$0.006] \\
    $D_4$ & $-$0.025 & [$-$0.049,\,$-$0.004] & [$-$0.066,\,$+$0.010] \\
    $D_7$, $D_8$ & $-$0.039 & [$-$0.066,\,$-$0.010] & [$-$0.089,\,$+$0.012] \\
    $D_7$ & $-$0.036 & [$-$0.060,\,$-$0.011] & [$-$0.074,\,$+$0.005] \\
    $D_8$ & $+$0.005 & [$-$0.012,\,$+$0.021] & [$-$0.021,\,$+$0.029] \\
    $D_{13}$ & $-$0.060 & [$-$0.089,\,$-$0.035] & [$-$0.110,\,$-$0.017] \\
    \colrule
    \emph{from COMPASS-9$+$hull} & & & \\
    $D_1$--$D_3$, $D_5$, $D_6$ (orbital) & $-$0.015 & [$-$0.041,\,$+$0.007] & [$-$0.055,\,$+$0.023] \\
    $D_1$--$D_3$ & $-$0.007 & [$-$0.030,\,$+$0.013] & [$-$0.039,\,$+$0.024] \\
    $D_5$, $D_6$ & $-$0.002 & [$-$0.015,\,$+$0.009] & [$-$0.024,\,$+$0.017] \\
    $D_4$ & $-$0.014 & [$-$0.029,\,$-$0.002] & [$-$0.042,\,$+$0.005] \\
    $D_7$, $D_8$ & $-$0.026 & [$-$0.050,\,$-$0.006] & [$-$0.061,\,$+$0.003] \\
    $D_7$ & $-$0.014 & [$-$0.034,\,$+$0.004] & [$-$0.043,\,$+$0.014] \\
    $D_8$ & $+$0.002 & [$-$0.009,\,$+$0.012] & [$-$0.016,\,$+$0.020] \\
    $D_{13}$ & $-$0.008 & [$-$0.025,\,$+$0.010] & [$-$0.036,\,$+$0.023] \\
    \colrule
    \emph{group distance (COMPASS-9)} & & & \\
    $D_{13}\to|\Delta M|$ & $-$0.017 & [$-$0.040,\,$+$0.003] & [$-$0.054,\,$+$0.020] \\
    $+|\Delta M|$ & $+$0.006 & [$-$0.010,\,$+$0.020] & [$-$0.021,\,$+$0.032] \\

  \end{tabular}
  \end{ruledtabular}
\end{table*}

\begin{figure*}[tbp]
  \centering
  \includegraphics[width=\textwidth]{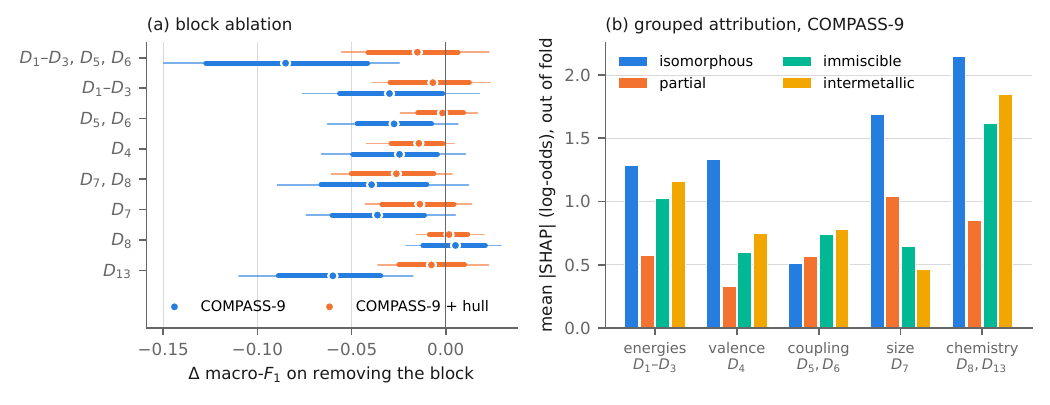}
  \caption{COMPASS-9.  (a)~Block ablation with and without the hull (paired change in
           LOEO macro-$F_1$, element-cluster and dyadic $95\%$ intervals).  (b)~Grouped
           out-of-fold TreeSHAP attribution (mean $|{\rm SHAP}|$, log-odds) per class.}
  \label{fig:compass}
\end{figure*}

\paragraph*{Attribution.}
Out-of-fold TreeSHAP values~\cite{lundberg2017,lundberg2020} (path-dependent variant, log-odds
scale, each pair from the two LOEO models that did not see one of its elements) are summed
within correlated groups, since $D_5$ and $D_6$ (Spearman $\rho=\rn{prim_magshap/magshap/corr/D5-D6/spearman}$),
and $D_8$ and $D_{13}$ ($\rho=\rn{prim_magshap/magshap/corr/D8-D13/spearman}$), are correlated
(Fig.~\ref{fig:compass}).  The group-distance and electronegativity group has the largest
attribution for the isomorphous, immiscible and intermetallic classes, and size for the
partial class.  The ablation separates the two members of that group: removing the group
distance $D_{13}$ costs \Gd{\Ab{COMPASS-9 -[D13]}} \Gy{\Ab{COMPASS-9 -[D13]}}, whereas removing the
electronegativity difference $D_8$ changes COMPASS-9 by \Gd{\Ab{COMPASS-9 -[D8]}} and
COMPASS-9$+$hull by \Gd{\Ab{COMPASS-9+hull -[D8]}}, so $D_8$ carries nothing that $D_{13}$
does not.  Attribution describes the fitted model, not physical causation; read with the
ablation, it says that without the hull the classifier draws on the group axis, size and the
orbital block, and that with the hull present no single descriptor is resolved under the dyadic
bootstrap, and only valence similarity under the element-cluster one
(group distance \Gd{\Ab{COMPASS-9+hull -[D13]}}, cluster \Gc{\Ab{COMPASS-9+hull -[D13]}}, dyadic
\Gy{\Ab{COMPASS-9+hull -[D13]}}).

\paragraph*{Same axes in MAGPIE.}
An out-of-fold TreeSHAP analysis of MAGPIE with the same models and folds, summing the mean
absolute attribution of the six statistics of each elemental property (Table~S10), ranks the periodic column and the Mendeleev number first (the
group axis), followed by the melting temperature, the ground-state volume, the covalent
radius (size), the space group and, seventh, the electronegativity.  Of the properties
COMPASS-9 lacks, none is individually load-bearing under the dyadic bootstrap: removing the space-group statistics changes MAGPIE by
\Gd{prim_extra/magfam/SpaceGroupNumber/drop}, the ground-state volume by
\Gd{prim_extra/magfam/GSvolume_pa/drop} and the melting temperature by
\Gd{prim_extra/magfam/MeltingT/drop} (cluster \Gc{prim_extra/magfam/MeltingT/drop}), and all
three together by \Gd{prim_extra/magfam/all three/drop} \Gy{prim_extra/magfam/all three/drop}
(Table~S11).  MAGPIE's advantage is thus carried by many correlated columns used together
rather than by one extra physical axis.

\paragraph*{Does COMPASS add to the best model?}
COMPASS-9$+$hull reaches \Fm{COMPASS-9+hull}, below MAGPIE$+$hull by
\rn{prim_sets/paired/MAGPIE+hull - COMPASS-9+hull/delta} (dyadic \Py{MAGPIE+hull - COMPASS-9+hull};
Bonferroni-adjusted $[\rs{r2_primary/primary/MAGPIE+hull - COMPASS-9+hull/dyadic_ci_bonf/0},
\rs{r2_primary/primary/MAGPIE+hull - COMPASS-9+hull/dyadic_ci_bonf/1}]$), and adding
COMPASS-9 to MAGPIE$+$hull changes it by \Pd{COMPASS+MAGPIE+hull - MAGPIE+hull}
\Py{COMPASS+MAGPIE+hull - MAGPIE+hull}.  The first difference excludes zero under both bootstraps at the
$95\%$ level (element-cluster \Gc{prim_sets/paired/MAGPIE+hull - COMPASS-9+hull}) but not after the Bonferroni
adjustment; Sec.~\ref{sec:res_robust} tests how far it holds.  The physics-built descriptors add no information
to composition plus hull.  Against the Miedema model with the same hull they keep an
advantage (\Pd{COMPASS-9+hull - Miedema+hull}, dyadic \Py{COMPASS-9+hull - Miedema+hull}),
again through the isomorphous class.

\subsection{Robustness}\label{sec:res_robust}

\paragraph*{Labels.}
Table~\ref{tab:robust} repeats the core comparisons on the preliminary manual labels (v1.0,
v1.1) and on the $5$~at.\% and half-$T_m$ variants.  On every
label set the hull scores above no hull and MAGPIE above COMPASS-9 (the latter resolved under both bootstraps
everywhere).  The hull gain on MAGPIE is \Gd{v10_sets/paired/MAGPIE+hull - MAGPIE} on both manual label sets, with
dyadic intervals \Gy{v10_sets/paired/MAGPIE+hull - MAGPIE} (v1.0) and \Gy{v11_sets/paired/MAGPIE+hull - MAGPIE} (v1.1).
The COMPASS-9 minus Miedema difference changes sign between label sets (\Pd{COMPASS-9 - Miedema} on v2.1,
\Gd{v10_sets/paired/COMPASS-9 - Miedema} \Gy{v10_sets/paired/COMPASS-9 - Miedema} on v1.0 and
\Gd{v11_sets/paired/COMPASS-9 - Miedema} \Gy{v11_sets/paired/COMPASS-9 - Miedema} on v1.1) and is unresolved on all of them.
The gap between MAGPIE$+$hull and COMPASS-9$+$hull is resolved under the dyadic bootstrap, only just,
on the primary labels and on the $5$~at.\% and half-$T_m$ variants, and not on the manual labels.
On the manual labels MAGPIE$+$hull scores about the same and COMPASS-9$+$hull higher, so the gap
narrows; per class the COMPASS-9$+$hull difference lies in the isomorphous class
(\rn{v10_sets/sets/COMPASS-9+hull/per_class/0} on v1.0 against \Fpc{COMPASS-9+hull}{0} on v2.1), not in
the partial class, which v2.1 scores higher (\Fpc{COMPASS-9+hull}{1} against
\rn{v10_sets/sets/COMPASS-9+hull/per_class/1}).  On the previous algorithmic version (v2.0) the gap is \Gd{r4_summary/v20_rerun/third_v20}
\Gy{r4_summary/v20_rerun/third_v20} with the same inputs.  The present code reproduces every archived v2.0 score
exactly when run on the v2.0 labels with the inputs of that run (largest difference
\rn{r4_summary/v20_rerun/max_abs_macro_diff}), so at fixed inputs the change between versions comes from the
$\ri{r4_summary/label_change/n_changed}$ relabelled systems alone.  Of these, $\ri{r4_summary/label_change/n_iso_added}$ gain the isomorphous label, in a class of
only $\ri{r4_summary/label_change/n_iso_v21}$ systems, and the isomorphous $F_1$ moves by up to
$\rn{r4_summary/v20_rerun/max_abs_iso_change}$ (Miedema; COMPASS-9$+$hull $\rs{r4_summary/v20_rerun/iso_f1/COMPASS-9+hull/change}$,
MAGPIE$+$hull $\rs{r4_summary/v20_rerun/iso_f1/MAGPIE+hull/change}$), against at most
$\rn{r4_summary/v20_rerun/max_abs_macro_change}$ in macro-$F_1$.  A comparison this close is decided by a handful of
systems in the smallest class.

\begin{table*}[tb]
  \caption{Robustness to the labels.  LOEO macro-$F_1$ (two-fold average, ten seeds) of the
           core sets on each label version, and the MAGPIE$+$hull (M$+$hull) minus COMPASS-9$+$hull
           (C-9$+$hull) difference $\Delta$ with its dyadic $95\%$ interval.}
  \label{tab:robust}
  \begin{ruledtabular}
  \small
  \begin{tabular}{lccccccc}
    Labels & Miedema & COMPASS-9 & MAGPIE & C-9$+$hull & M$+$hull & $\Delta$ & dyadic CI \\
    \colrule
    v2.1 (2 at.\%, 298 K) & 0.707 & 0.692 & 0.790 & 0.789 & 0.830 & $+$0.041 & [$+$0.006,\,$+$0.082] \\
    v2.1, 5 at.\% & 0.691 & 0.687 & 0.786 & 0.789 & 0.831 & $+$0.042 & [$+$0.005,\,$+$0.083] \\
    v2.1, $T_m/2$ & 0.702 & 0.690 & 0.791 & 0.792 & 0.833 & $+$0.042 & [$+$0.008,\,$+$0.085] \\
    v1.1 (manual) & 0.688 & 0.706 & 0.798 & 0.808 & 0.833 & $+$0.025 & [$-$0.011,\,$+$0.062] \\
    v1.0 (manual) & 0.687 & 0.702 & 0.795 & 0.809 & 0.829 & $+$0.020 & [$-$0.015,\,$+$0.057] \\

  \end{tabular}
  \end{ruledtabular}
\end{table*}

\paragraph*{Descriptor conventions.}
Each correction of Sec.~\ref{sec:methods} was applied one at a time (Table~S4).  On the
v2.1 labels the mean single-seed macro-$F_1$ of COMPASS-9 is
\rn{ladder_v2.1/v1/COMPASS-9/avg_mean} with the preliminary inputs (v1, Am removed) and
\rn{ladder_v2.1/v9c/COMPASS-9/avg_mean} with all corrections
(\rn{ladder_v2.1/v9/COMPASS-9/avg_mean} with the low-cutoff levels of the $\ri{encut/n_low}$ atoms of Sec.~S2);
the unaligned eigenvalues give
\rn{ladder_v2.1/v8/COMPASS-9/avg_mean}, the rerun-state eigenvalues
\rn{ladder_v2.1/v9rc/COMPASS-9/avg_mean} and the highest-occupied-level rule
\rn{ladder_v2.1/v8h/COMPASS-9/avg_mean}.  Two further rungs replace the free-atom levels themselves.
(i)~Non-spin-polarised atoms with fractional (smeared) occupation, which removes the spin splitting
of the open-shell $3d$ atoms: of the $\ri{r3_summary/rungs/sph2/n}$ atoms
$\ri{r3_summary/rungs/sph2/n_spherical}$ come out spherical (the occupation of each $m$ component of a
shell within $0.02$~$e$ of the others), and COMPASS-9 gives
\rn{ladder_v2.1/v10s2c/COMPASS-9/avg_mean} with these levels and
\rn{ladder_v2.1/v10s2rc/COMPASS-9/avg_mean} with the non-spherical atoms kept at their final levels.
(ii)~All lanthanides trivalent, with the $f$ shell in the core and the configuration $6s^25d^1$, so that
every lanthanide is $d$-dominant: \rn{ladder_v2.1/v10tc/COMPASS-9/avg_mean}.  Both rungs were defined
before their first scores were computed, and repeated unchanged on the final inputs (Sec.~S3).  Over all $\ri{ladder_summary_v2.1/COMPASS-9/n_rungs}$ rungs
COMPASS-9 spans \rn{ladder_summary_v2.1/COMPASS-9/min}--\rn{ladder_summary_v2.1/COMPASS-9/max} and
COMPASS-9$+$hull \rn{ladder_summary_v2.1/COMPASS-9+hull/min}--\rn{ladder_summary_v2.1/COMPASS-9+hull/max},
against seed standard deviations of at most \rn{ladder_summary_v2.1/COMPASS-9/sd_max}.  This
range is small beside the MAGPIE--COMPASS-9 gap and inside the interval of the
COMPASS-9--Miedema comparison, so those two conclusions do not depend on the descriptor
conventions or on the free-atom state.  The third primary comparison, MAGPIE$+$hull against
COMPASS-9$+$hull, has a point estimate (\rn{prim_sets/paired/MAGPIE+hull - COMPASS-9+hull/delta}) larger than
the range of COMPASS-9$+$hull over the rungs (\rn{ladder_summary_v2.1/COMPASS-9+hull/spread_shown}), so the
descriptor conventions do not change its sign, though they can move its interval: the recomputed free-atom levels of
Sec.~S2 shifted it from just including zero to just excluding it at the $95\%$ level.  It is not resolved after the
Bonferroni adjustment ($[\rs{r2_primary/primary/MAGPIE+hull - COMPASS-9+hull/dyadic_ci_bonf/0},
\rs{r2_primary/primary/MAGPIE+hull - COMPASS-9+hull/dyadic_ci_bonf/1}]$) or with whole families held out; we
therefore do not treat the advantage of MAGPIE$+$hull as established.

\paragraph*{Learners and families.}
Of five other learners without tuning (Table~S6), random forest, histogram gradient
boosting and the multilayer perceptron give both orderings, MAGPIE above COMPASS-9 and
MAGPIE$+$hull above COMPASS-9$+$hull, with dyadic intervals excluding zero (the second more clearly
than with XGBoost); logistic
regression reproduces the first (\Gd{prim_extra/learners/LR/MAGPIE - COMPASS-9}) but not the
second (\Gd{prim_extra/learners/LR/MAGPIE+hull - COMPASS-9+hull}
\Gy{prim_extra/learners/LR/MAGPIE+hull - COMPASS-9+hull}); and the RBF support-vector
machine resolves neither (\Gd{prim_extra/learners/SVM/MAGPIE - COMPASS-9} and
\Gd{prim_extra/learners/SVM/MAGPIE+hull - COMPASS-9+hull}).  The MAGPIE advantage is
therefore a property of the representation under flexible learners, not of every learner;
COMPASS-9 against Miedema is unresolved under all five (paired on the $\ri{prim_extra/learners/SVM/COMPASS-9 - Miedema/n}$
systems with Miedema parameters, Table~S6; largest absolute difference
\Gd{prim_extra/learners/RF/COMPASS-9 - Miedema} for random forest, dyadic
\Gy{prim_extra/learners/RF/COMPASS-9 - Miedema}).  Holding out whole chemical families
lowers the score of every set on average (family-mean macro-$F_1$ \rn{prim_shaplofo/lofo/COMPASS-9/mean}
COMPASS-9, \rn{prim_shaplofo/lofo/MAGPIE/mean} MAGPIE,
\rn{prim_shaplofo/lofo/COMPASS-9+hull/mean} COMPASS-9$+$hull,
\rn{prim_shaplofo/lofo/MAGPIE+hull/mean} MAGPIE$+$hull).  Paired over the same held-out families
(element-cluster bootstrap within each family), MAGPIE stays above COMPASS-9
(\Gd{prim_lofopair/lofopair/MAGPIE - COMPASS-9} \Gc{prim_lofopair/lofopair/MAGPIE - COMPASS-9}) and the hull
still adds to MAGPIE (\Gd{prim_lofopair/lofopair/MAGPIE+hull - MAGPIE} \Gc{prim_lofopair/lofopair/MAGPIE+hull - MAGPIE}),
and the difference between MAGPIE$+$hull and COMPASS-9$+$hull is not resolved
(\Gd{prim_lofopair/lofopair/MAGPIE+hull - COMPASS-9+hull} \Gc{prim_lofopair/lofopair/MAGPIE+hull - COMPASS-9+hull});
under LOEO both bootstraps resolve it at the $95\%$ level.  The $p$-block is the hardest family
for both COMPASS-9 (\rn{prim_shaplofo/lofo/COMPASS-9/p-block/macro}) and MAGPIE
(\rn{prim_shaplofo/lofo/MAGPIE/p-block/macro}), so the difficulty is not specific to the orbital descriptors.  The actinide family ($\ri{r2_actinide/n_actinide}$ systems,
only $\ri{r2_actinide/n_actinide_actinide}$ of them actinide--actinide) is the hardest for MAGPIE$+$hull
(\rn{prim_shaplofo/lofo/MAGPIE+hull/actinide/macro}) and second hardest, after the $p$-block, for MAGPIE
(\rn{prim_shaplofo/lofo/MAGPIE/actinide/macro}).  It is the only one of the $\ri{r4_summary/family_hull/n_families}$ families in which
the hull lowers the score of both sets (COMPASS-9 \rn{prim_shaplofo/lofo/COMPASS-9/actinide/macro} to \rn{prim_shaplofo/lofo/COMPASS-9+hull/actinide/macro},
MAGPIE \rn{prim_shaplofo/lofo/MAGPIE/actinide/macro} to \rn{prim_shaplofo/lofo/MAGPIE+hull/actinide/macro}; Table~S7): with the family held out,
the relation between hull and class learned on the other elements does not carry over to it.  We have not traced this
further.  Descriptively,
its systems are more often intermetallic ($\rp{r2_actinide/share_actinide/intermetallic}\%$ against
$\rp{r2_actinide/share_rest/intermetallic}\%$ for the rest) and less often immiscible
($\rp{r2_actinide/share_actinide/immiscible}\%$ against $\rp{r2_actinide/share_rest/immiscible}\%$), and
with the family held out the learner must extrapolate to Th, U, Np and Pu, three of which have a $5f$ valence shell absent from
the training elements.  Even with the family in training,
Np, with only $\ri{r2_actinide/n_systems/Np}$ systems, is the worst-predicted element (LOEO macro-$F_1$ \rn{r2_primary/per_element/MAGPIE+hull/Np} for MAGPIE$+$hull;
per-element scores in Fig.~S1, where elements with few systems are marked).

\paragraph*{Magnetic and $f$-block subsets.}
Without pairs containing Cr, Mn, Fe, Co or Ni, MAGPIE exceeds COMPASS-9 by
\Gd{prim_sets/subsets/no magnetic 3d/MAGPIE - COMPASS-9}; on those pairs alone by
\Gd{prim_sets/subsets/magnetic 3d only/MAGPIE - COMPASS-9}
(dyadic \Gy{prim_sets/subsets/magnetic 3d only/MAGPIE - COMPASS-9}).  On pairs containing a
lanthanide or actinide the difference is \Gd{prim_sets/subsets/f-block only/MAGPIE - COMPASS-9}
\Gy{prim_sets/subsets/f-block only/MAGPIE - COMPASS-9}, not resolved.

\paragraph*{Calibration and conformal sets.}
MAGPIE$+$hull is reasonably calibrated (ten-bin ECE
\rn{r2_primary/calibration/MAGPIE+hull/ece}, Brier score
\rn{r2_primary/calibration/MAGPIE+hull/brier}; Table~S9).  Label-conditional split-conformal
sets~\cite{vovk2005,angelopoulos2023}, calibrated on out-of-fold predictions of pairs sharing
no element with the test pair, reach per-class coverage close to nominal; at $\alpha=0.1$,
where the nominal error is close to the per-label error of the classifier and single answers
are expected for most pairs, the partial class receives a single answer for only
\rp{prim_conf/conformal/MAGPIE+hull/0.1/partial/singleton_frac}\% of systems.  At
$\alpha=0.05$ and $0.01$ the singleton fractions fall as expected; the accuracy of the single
answers is equal to, or slightly below, that of the thresholded predictions on the same pairs
(Table~S8).

\subsection{Pure-metal bonding check}\label{sec:res_physics}

\begin{figure}[tbp]
  \centering
  \includegraphics[width=\columnwidth]{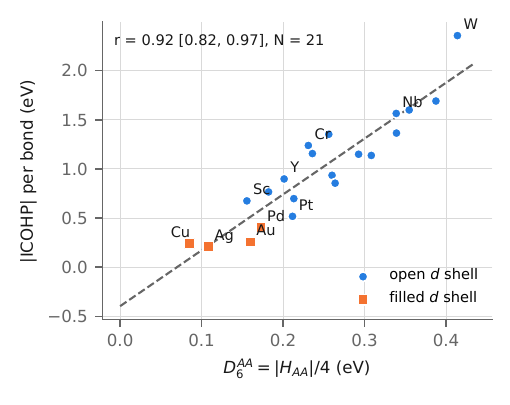}
  \caption{Harrison coupling energy $D_6^{AA}=|H_{AA}|/4$ (tabulated $r_d$, elemental
           nearest-neighbour distance) versus DFT+LOBSTER $|{\rm ICOHP}|$ ($s+d$ projection) per
           nearest-neighbour bond for the $\ri{r2_bonding/all22_D6/n}$ transition and noble metals with a non-spin-polarised
           LOBSTER calculation; line: two-parameter
           least-squares fit.  Filled-$d$ metals are marked.}
  \label{fig:pure_metal}
\end{figure}

For an elemental metal $D_1=0$, so $D_6^{AA}=|H_{AA}|/4$ identically and the check below
tests the Harrison coupling with tabulated $r_d$ and the elemental nearest-neighbour
distance ($1.809\,r_0$ for fcc and ideal hcp, $1.759\,r_0$ for bcc), against the DFT+LOBSTER
nearest-neighbour $|{\rm ICOHP}|$~\cite{dronskowski1993,deringer2011,nelson2020lobster}.  Over
the $\ri{r2_bonding/all22_D6/n}$ transition and noble metals whose LOBSTER calculation was
run without spin polarisation (this excludes Mn, Fe, Co and Ni, which are computed spin-polarised;
Zn and Cd are excluded because their
filled $d$ shell is treated as core in the descriptors, so $D_6$ has no $d$--$d$ coupling for them), Pearson
$r=\rn{r2_bonding/all22_D6/r}$ ($95\%$ CI $[\rn{r2_bonding/all22_D6/r_ci95/0},
\rn{r2_bonding/all22_D6/r_ci95/1}]$); the two-parameter fit has slope
\rn{r2_bonding/all22_D6/slope}, intercept \rn{r2_bonding/all22_D6/intercept}~eV and
$R^2=\rn{r2_bonding/all22_D6/R2_two_param}$ (Fig.~\ref{fig:pure_metal}).  The five lowest ratios
$|{\rm ICOHP}|/D_6^{AA}$ belong to the filled and nearly filled $d$ shells (Au, Ag, Pd, Pt, Cu;
Table~S13), consistent with a filled $d$ band contributing no net $d$--$d$ bonding whatever the
hopping, band filling being a quantity $D_6$ does not contain.  Multiplying $D_6^{AA}$ by the Friedel bond order
$N_d(10-N_d)/10$ does not improve the correlation
($r=\rn{r2_bonding/all22_D6F/r}$), so we do not add a filling term to the classifier.  On a per-atom basis
(the per-bond values times $Z/2$, with first-shell coordination $Z=8$ for bcc and $12$ for fcc and hcp) the
correlation is $r=\rn{r2_bonding/all22_per_atom/r}$ ($95\%$ CI $[\rn{r2_bonding/all22_per_atom/r_ci95/0},
\rn{r2_bonding/all22_per_atom/r_ci95/1}]$).  These values are $s+d$ projections, LOBSTER's default
basis for the $d$-block elements, and the check depends on that basis: where the basis set offers a valence
$p$ shell (Pd, Ag, Ir, Pt and Au) adding it raises $|{\rm ICOHP}|$ by a factor of
$\rp{pure26sens/factor_min_div100}$--$\rp{pure26sens/factor_max_div100}$, the correlation falls to
$r=\rn{pure26sens/with_p/r}$ ($95\%$ CI $[\rn{pure26sens/with_p/r_ci95/0},\rn{pure26sens/with_p/r_ci95/1}]$),
and of the filled-$d$ metals only Cu, for which the basis set has no valence $p$ function, keeps one of
the lowest ratios (Sec.~S9; this comparison mixes bases, with the valence $p$ shell for
$\ri{pure26sens/n_elements}$ metals and without it for the other $\ri{pure26sens/n_without_p}$).  This
check therefore shows that the coupling correlates with the $s+d$-projected DFT bond strength of pure
metals, not that it reproduces its energy scale (the slope is far from one and the intercept non-zero),
nor that it tracks the full bond including the $sp$ contribution; we make no claim
about alloy bonding (a nine-alloy comparison and its limits are in Sec.~S9 and Table~S14).

\subsection{Unassessed binaries}\label{sec:unassessed}

Of the binaries of the $68$ elements, $\ri{q22_summary/n_unassessed}$ have no assessment in
the collection.  We trained COMPASS-9 and MAGPIE with the hull features (without the bulk
modulus, which is missing far more often for unassessed systems) on all
$\ri{q22_summary/n_train}$ labelled systems and give, for each unassessed system, the four
class probabilities and the per-class conformal decision at $\alpha=0.1$, calibrated on the
LOEO out-of-fold predictions of the same two models (hull without the bulk modulus) on the labelled
systems (available with the label files and in the explorer).  The conformal sets of Sec.~\ref{sec:res_robust} and Table~S8 are those of
the full models with the bulk modulus, evaluated on the labelled systems.  For MAGPIE$+$hull, all four class decisions
are single answers for \rp{q22_summary/MAGPIE+hull(no bulk)/frac_all_classes_certain}\% of the
unassessed systems; the two models agree on the full predicted label set for
\rp{q22_summary/agreement_C9h_MAGh}\%.  The predicted rates of compound formation
(\rp{q22_summary/MAGPIE+hull(no bulk)/pred_positive_rate/intermetallic}\%) and immiscibility
(\rp{q22_summary/MAGPIE+hull(no bulk)/pred_positive_rate/immiscible}\%) differ from the
training prevalences (\rp{q22_summary/MAGPIE+hull(no bulk)/train_positive_rate/intermetallic}\%
and \rp{q22_summary/MAGPIE+hull(no bulk)/train_positive_rate/immiscible}\%): unassessed pairs
are more often alkali-metal pairs (with transition metals or lanthanides, mostly immiscible
combinations) and less often pairs of two transition metals than assessed ones.  The calibration assumes that unassessed systems resemble assessed
ones; they are less studied, so the coverage is a guide, not a guarantee.

\section{Discussion}\label{sec:discussion}

\paragraph*{What the benchmark shows.}
Two results are resolved under both bootstraps on the primary labels and hold under the further tests: the
hull gain also after the Bonferroni adjustment (only just) and with families held out, and the lead of
composition statistics over the physics-built descriptors on every label set and with families held out.  The per-system convex hull adds
information to composition statistics, and the gain survives the missingness controls; it
is smaller, \Gd{prim_icsd/controls/hull gain given n_icsd} \Gy{prim_icsd/controls/hull gain given n_icsd} on $\ri{prim_icsd/controls/hull gain given n_icsd/n}$ systems, measured against composition plus a count of experimentally
reported structures, which partly encodes the label.  A representation of tabulated elemental properties beats the
classical few-parameter rules and nine physics-built descriptors.  With the hull present, composition statistics
lead COMPASS-9 (\Pd{MAGPIE+hull - COMPASS-9+hull}); the lead excludes zero at the $95\%$ level on the algorithmic
labels but not after the Bonferroni adjustment or with families held out, so we do not treat it as established.  A further result is a bounded null: adding the physics-built descriptors to composition plus hull changes
macro-$F_1$ by \Pd{COMPASS+MAGPIE+hull - MAGPIE+hull} \Py{COMPASS+MAGPIE+hull - MAGPIE+hull},
so any gain they could bring is small.  Within COMPASS-9 the orbital-energy and
coupling block has a resolved contribution only when the hull is absent, and in both
representations the largest attribution falls on the periodic group, with size leading for the
partial class.  In this sense the learned models rediscover the Pettifor axis and, for bounded
solubility, the Hume--Rothery size axis, and the free-atom
tight-binding couplings, with tabulated radii and vacuum-aligned eigenvalues, add no
resolved information beyond them and the hull.  We take this as a clean negative result
for descriptors of this type at this data scale, not as a statement that bonding physics
is irrelevant: the hull itself is a bonding quantity, computed for the pair rather than
assembled from the elements.  That composition statistics do not recover it is consistent with
the finding that formation energies learned from composition predict compound stability
poorly~\cite{bartel2020}.

\paragraph*{Relation to earlier work.}
Deffrennes \emph{et al.}~\cite{deffrennes2022} classified binary phase diagrams with
features derived from elemental properties and assessed diagrams of a different scope and
class scheme; the two benchmarks are complementary, and the label files released here allow
a direct comparison on common systems.  Our benchmark differs in three respects: its labels are
extracted from the equilibrium vertex grid by fixed rules, they keep the partial class,
and every learning comparison is paired on identical folds.

\paragraph*{Limitations.}
The labels are properties of CALPHAD models, not of experiment.  They are broadly
consistent with a literature solubility compilation~\cite{goodall2019} where the two are
comparable (Sec.~\ref{sec:resource}), but a reading of the original experimental reports and a second,
independent human reading of a random sample, which would bound the error rate of the
algorithmic rules themselves, are not yet done.  Room-temperature solubilities are model extrapolations; the half-$T_m$
variant shows that the resolved conclusions do not depend on this choice.  The free-atom eigenvalues
of several open-shell atoms are not unique (up to \rn{align_gates/gate1_max_68}~eV on rerun and
\rn{align_gates/gate2_max}~eV between cell sizes), which the descriptor ladder shows to be immaterial for
classification.  Recomputing the $\ri{encut/n_low}$ atoms whose original run used too low a plane-wave cutoff
(Sec.~S2) moves the single-seed scores little (COMPASS-9 \rn{ladder_v2.1/v9/COMPASS-9/avg_mean} before and
\rn{ladder_v2.1/v9c/COMPASS-9/avg_mean} after, COMPASS-9$+$hull \rn{ladder_v2.1/v9/COMPASS-9+hull/avg_mean} and
\rn{ladder_v2.1/v9c/COMPASS-9+hull/avg_mean}), but enough to carry the interval of the MAGPIE$+$hull minus
COMPASS-9$+$hull comparison across zero at the $95\%$ level, one reason that comparison is not treated as established.  The descriptors carry no magnetic information: spin polarisation enters
only through the free-atom eigenvalues.  The labels of $\ri{r4_summary/low_band/n_read_below_stated_range}$
low-temperature systems rest on Gibbs-energy functions extrapolated below their stated range (flagged in the label
files).  The benchmark has
$970$ systems, and we have not tested whether a larger set would change the comparisons.

\section{Conclusion}\label{sec:conclusion}

We have built a $970$-system, four-class benchmark of binary-alloy phase behaviour labelled
algorithmically from equilibrium calculations of CALPHAD assessments, cross-linked to a
three-source DFT database, and used it to compare composition statistics, classical rules,
per-system DFT stability and physics-built orbital descriptors under one protocol.
Composition statistics are the strongest single representation (\Fm{MAGPIE}); the
per-system hull adds \Pd{MAGPIE+hull - MAGPIE} (dyadic \Py{MAGPIE+hull - MAGPIE}), robust to
missingness controls, smaller measured against composition plus a count of reported
structures (\Gd{prim_icsd/controls/hull gain given n_icsd} \Gy{prim_icsd/controls/hull gain given n_icsd}), and present in point estimate in both assessment-year strata and with each
single database; COMPASS-9 is not resolved from the
Miedema model, its orbital-energy and coupling block has no resolved contribution once the hull is present
(\Gd{\Ab{COMPASS-9+hull -[orbital D1-D3,D5,D6]}}), and it adds nothing to composition statistics plus hull.  Of the two kinds of DFT quantity
tested, only the pair-specific hull gave a resolved gain.  The labels, inputs, code and
predictions for the unassessed binaries are available for further work.

\begin{table*}[t]
  \caption{Per-element inputs, $Z$-sorted in two blocks read left to right.  $r_0$ and
           $r_d$ in \AA; $\varepsilon$ in eV relative to the vacuum level.}
  \label{tab:elements}
  \begin{ruledtabular}
  \small
  \setlength{\tabcolsep}{2.2pt}
  \begin{tabular}{lcccccc@{\hspace{1.4em}}lcccccc}
    El. & $\bm v$ & $r_0$ & $r_d$ & $\chi$ & dom. & $\varepsilon$ &
    El. & $\bm v$ & $r_0$ & $r_d$ & $\chi$ & dom. & $\varepsilon$ \\
    \colrule
    Li & (1,0,0,0) & 1.73 & -- & 0.97 & 2s & $-$3.23 & Sb & (2,3,0,0) & 1.93 & -- & 1.82 & 5p & $-$5.46 \\
Be & (2,0,0,0) & 1.24 & -- & 1.47 & 2s & $-$5.61 & Te & (2,4,0,0) & 2.01 & -- & 2.01 & 5p & $-$6.35 \\
Na & (1,0,0,0) & 2.11 & -- & 1.01 & 3s & $-$3.04 & Cs & (1,0,0,0) & 3.04 & -- & 0.86 & 6s & $-$2.27 \\
Mg & (2,0,0,0) & 1.77 & -- & 1.23 & 3s & $-$4.70 & Ba & (2,0,0,0) & 2.47 & -- & 0.97 & 6s & $-$3.23 \\
Al & (2,1,0,0) & 1.58 & -- & 1.47 & 3p & $-$3.09 & La & (2,0,1,0) & 2.07 & 1.70 & 1.08 & 5d & $-$3.23 \\
Si & (2,2,0,0) & 1.68 & -- & 1.74 & 3p & $-$4.60 & Ce & (2,0,1,1) & 2.02 & 1.66 & 1.06 & 5d & $-$3.07 \\
K & (1,0,0,0) & 2.63 & -- & 0.91 & 4s & $-$2.54 & Pr & (2,0,0,3) & 2.02 & -- & 1.07 & 6s & $-$3.53 \\
Ca & (2,0,0,0) & 2.18 & -- & 1.04 & 4s & $-$3.76 & Nd & (2,0,0,4) & 2.01 & -- & 1.07 & 6s & $-$3.53 \\
Sc & (2,0,1,0) & 1.81 & 1.24 & 1.20 & 3d & $-$3.56 & Sm & (2,0,0,6) & 1.99 & -- & 1.07 & 6s & $-$3.55 \\
Ti & (2,0,2,0) & 1.62 & 1.08 & 1.32 & 3d & $-$2.60 & Eu & (2,0,0,7) & 2.26 & -- & 1.01 & 6s & $-$3.61 \\
V & (2,0,3,0) & 1.49 & 0.98 & 1.45 & 3d & $-$3.12 & Gd & (2,0,1,7) & 1.99 & 1.64 & 1.11 & 5d & $-$2.67 \\
Cr & (1,0,5,0) & 1.42 & 0.90 & 1.56 & 3d & $-$3.70 & Tb & (2,0,0,9) & 1.97 & -- & 1.10 & 6s & $-$3.88 \\
Mn & (2,0,5,0) & 1.43 & 0.86 & 1.60 & 3d & $-$8.32 & Dy & (2,0,0,10) & 1.96 & -- & 1.10 & 6s & $-$3.87 \\
Fe & (2,0,6,0) & 1.41 & 0.80 & 1.64 & 3d & $-$6.29 & Ho & (2,0,0,11) & 1.95 & -- & 1.10 & 6s & $-$3.86 \\
Co & (2,0,7,0) & 1.38 & 0.76 & 1.70 & 3d & $-$5.61 & Er & (2,0,0,12) & 1.94 & -- & 1.11 & 6s & $-$3.89 \\
Ni & (2,0,8,0) & 1.38 & 0.71 & 1.75 & 3d & $-$5.24 & Tm & (2,0,0,13) & 1.96 & -- & 1.11 & 6s & $-$3.92 \\
Cu & (1,0,10,0) & 1.41 & 0.67 & 1.75 & 3d & $-$4.97 & Yb & (2,0,0,14) & 2.14 & -- & 1.06 & 6s & $-$3.90 \\
Zn & (2,0,0,0) & 1.54 & -- & 1.66 & 4s & $-$5.98 & Lu & (2,0,1,14) & 1.92 & 1.58 & 1.14 & 5d & $-$2.15 \\
Ga & (2,1,0,0) & 1.67 & -- & 1.82 & 4p & $-$2.87 & Hf & (2,0,2,0) & 1.75 & 1.44 & 1.23 & 5d & $-$3.37 \\
Ge & (2,2,0,0) & 1.75 & -- & 2.02 & 4p & $-$4.41 & Ta & (2,0,3,0) & 1.63 & 1.34 & 1.33 & 5d & $-$4.38 \\
As & (2,3,0,0) & 1.73 & -- & 2.20 & 4p & $-$5.91 & W & (2,0,4,0) & 1.55 & 1.27 & 1.40 & 5d & $-$4.09 \\
Rb & (1,0,0,0) & 2.81 & -- & 0.89 & 5s & $-$2.44 & Re & (2,0,5,0) & 1.52 & 1.20 & 1.46 & 5d & $-$6.44 \\
Sr & (2,0,0,0) & 2.38 & -- & 0.99 & 5s & $-$3.52 & Os & (2,0,6,0) & 1.49 & 1.13 & 1.52 & 5d & $-$6.70 \\
Y & (2,0,1,0) & 1.99 & 1.58 & 1.11 & 4d & $-$3.07 & Ir & (2,0,7,0) & 1.50 & 1.08 & 1.55 & 5d & $-$6.24 \\
Zr & (2,0,2,0) & 1.77 & 1.41 & 1.22 & 4d & $-$3.90 & Pt & (1,0,9,0) & 1.53 & 1.04 & 1.44 & 5d & $-$6.14 \\
Nb & (1,0,4,0) & 1.63 & 1.28 & 1.23 & 4d & $-$3.77 & Au & (1,0,10,0) & 1.59 & 1.01 & 1.42 & 5d & $-$6.84 \\
Mo & (1,0,5,0) & 1.55 & 1.20 & 1.30 & 4d & $-$4.56 & Hg & (2,0,0,0) & 1.77 & -- & 1.44 & 6s & $-$6.82 \\
Ru & (1,0,7,0) & 1.48 & 1.05 & 1.42 & 4d & $-$5.48 & Tl & (2,1,0,0) & 1.90 & -- & 1.44 & 6p & $-$2.62 \\
Rh & (1,0,8,0) & 1.49 & 0.99 & 1.45 & 4d & $-$6.04 & Pb & (2,2,0,0) & 1.93 & -- & 1.55 & 6p & $-$3.94 \\
Pd & (0,0,10,0) & 1.50 & 0.94 & 1.35 & 4d & $-$4.02 & Bi & (2,3,0,0) & 2.04 & -- & 1.67 & 6p & $-$5.17 \\
Ag & (1,0,10,0) & 1.60 & 0.89 & 1.42 & 4d & $-$7.40 & Th & (2,0,2,0) & 1.99 & 1.64 & 1.11 & 6d & $-$3.41 \\
Cd & (2,0,0,0) & 1.73 & -- & 1.46 & 5s & $-$5.66 & U & (2,0,1,3) & 1.70 & 1.40 & 1.22 & 6d & $-$2.49 \\
In & (2,1,0,0) & 1.84 & -- & 1.49 & 5p & $-$2.78 & Np & (2,0,1,4) & 1.66 & 1.37 & 1.22 & 6d & $-$2.28 \\
Sn & (2,2,0,0) & 1.86 & -- & 1.72 & 5p & $-$4.16 & Pu & (2,0,0,6) & 1.70 & -- & 1.22 & 7s & $-$3.85 \\

  \end{tabular}
  \end{ruledtabular}
\end{table*}

\paragraph*{Data and code availability.}
The label files (v1.0, v1.1, v2.0, and v2.1 with its variants), the per-element inputs, the
per-pair descriptors, the fold assignments, the analysis code and the predictions for the
unassessed systems are available from the authors on request.  Every system, with its labels,
diagram and predictions, can be explored at \url{https://akhtar07.github.io/compass-explorer/}.
The Supplemental Material (ancillary file) gives the label rules, per-element inputs, the descriptor
ladder, the additional controls and the bonding comparisons.

\begin{acknowledgments}
We acknowledge the National Supercomputing Mission (NSM) for computing resources on
the PARAM Rudra 20\,PF HPC System and on PARAM Sanganak at IIT Kanpur, implemented by
the Centre for Development of Advanced Computing (C-DAC) and supported by the Ministry
of Electronics and Information Technology (MeitY) and the Department of Science and
Technology (DST), Government of India.  We thank the ICME National Hub, IIT Kanpur, and
the Computer Centre, IIT Kanpur, for providing HPC facilities.
M.~F.~A.\ acknowledges the Prime Minister's Research Fellows (PMRF)
scheme.
\end{acknowledgments}

\appendix

\section{Per-element inputs}\label{app:elements}

Table~\ref{tab:elements} lists, for each element, the valence-occupation vector, the
Wigner--Seitz radius $r_0$, the Harrison $d$-state radius $r_d$ (``--'' where no $d$ state
is used), the Allred--Rochow electronegativity, the dominant orbital and its vacuum-aligned
centroid.  POTCARs, the dominant-orbital centroids, the vacuum offsets and the largest rerun and
cell-size deviations are in Table~S3; every valence level is in Table~S15.

\bibliography{compass_refs}

\end{document}